\documentclass[11pt]{article}
\usepackage[T1]{fontenc}
\usepackage[margin=1.04in]{geometry}
\usepackage{amsmath,amssymb,amsthm,mathtools}
\usepackage[hidelinks]{hyperref}
\hypersetup{pdftitle={Universality of Support Transitions and Counting Laws for Sibson Mutual Information over the Peak-Constrained Scalar Gaussian Channel},
 pdfauthor={Luyao Fan, Jiayang Zou, Jiayang Gao, Jia Wang}}
\newtheorem{theorem}{Theorem}[section]
\newtheorem{proposition}[theorem]{Proposition}
\newtheorem{lemma}[theorem]{Lemma}

\theoremstyle{remark}

\numberwithin{equation}{section}
\allowdisplaybreaks[2]

\title{Universality of Support Transitions and Counting Laws\\
for Sibson Mutual Information over the Peak-Constrained Scalar Gaussian Channel}
\author{Luyao Fan\textsuperscript{1}, Jiayang Zou\textsuperscript{2}, Jiayang Gao\textsuperscript{1}, and Jia Wang\textsuperscript{1}\\[0.5ex]
\small \textsuperscript{1}Shanghai Jiao Tong University, Shanghai, China; \texttt{\char123 fanluyao, gjy0515, jiawang\char125 @sjtu.edu.cn}\\
\small \textsuperscript{2}Stanford University, Stanford, CA, USA; \texttt{jyangzou@stanford.edu}}

\date{}

\begin{document}
\maketitle

\begin{abstract}
Let \(C_\alpha(A)\) be the maximum of Sibson's \(\alpha\)-mutual information over a scalar Gaussian channel with unit noise variance and peak amplitude \(A\), and let \(N_\alpha(A)\) count the positive-mass atoms of its maximizing input. For every finite order \(\alpha>0\), we prove that the optimizer is unique, symmetric, finitely discrete, and occupies both amplitude endpoints. Its support count increases by one across each of a sequence of nonintersecting real-analytic threshold curves in the \((A,\alpha)\)-plane, alternating between central atom births and splits. At every threshold, capacity is continuously differentiable in amplitude and its second derivative jumps upward. The threshold curves admit nonsingular continuation in the order parameter from \(\alpha=1/2\), where capacity takes the closed form \(\log(\mathbf1^\top R^{-1}\mathbf1)\) with \(R_{ij}=e^{-(x_i-x_j)^2/8}\) on the optimal support \(\{x_i\}\).

For every fixed \(\alpha>0\), we establish the exact high-amplitude counting law
\[
 N_\alpha(A)\sim\frac32\left(\frac{3}{16\pi^2}\right)^{1/3}
             (\sqrt{\alpha}\,A)^{4/3}
 \qquad (A\to\infty),
\]
together with the universal macroscopic counting density and local spacing and probability profiles in rescaled coordinates. A rank-shift determinant comparison for ordered reflecting bridges controls local crowding uniformly in the number of nodes, and a localized Fourier argument determines the limiting density. Finally, a unique discrete half-line equilibrium determines a boundary excess \(\alpha_*(\alpha)\) that governs the entire algebraic expansion of capacity:
\[
 C_\alpha(A)=\log\!\left(
 \frac{2(\sqrt{\alpha}\,A+\alpha_*(\alpha))}
 {\sqrt{2\pi}\,\alpha^{\alpha/[2(\alpha-1)]}}\right)
 +O_\alpha(e^{-c_\alpha A^{2/3}}),
\]
with the continuous limit at \(\alpha=1\), and its amplitude derivative satisfies \(\partial_A C_\alpha(A)=\sqrt{\alpha}/(\sqrt{\alpha}\,A+\alpha_*(\alpha))+O_\alpha(e^{-c_\alpha' A^{2/3}})\).
\end{abstract}

\begingroup
\small
\makeatletter
\renewcommand*\l@section[2]{\@dottedtocline{1}{0em}{1.5em}{#1}{#2}}
\makeatother
\tableofcontents
\endgroup

\section{Introduction and main results}\label{sec:intro}

Consider the discrete-time scalar additive white Gaussian noise (AWGN) channel
\[
 Y=X+Z,\qquad Z\sim\mathcal N(0,1),
\]
where \(Z\) is independent of \(X\) and the input is subject to the peak-amplitude constraint \(X\in I_A:=[-A,A]\) with \(A>0\). Let \(\phi_\sigma(y)=(2\pi\sigma^2)^{-1/2}e^{-y^2/(2\sigma^2)}\) be the centered Gaussian density of standard deviation \(\sigma>0\), write \(\phi=\phi_1\), and set \(d\gamma(y)=\phi(y)\,dy\). For any probability measure \(\pi\in\mathcal P(I_A)\) and any order \(\alpha\in(0,\infty)\setminus\{1\}\), Sibson's \(\alpha\)-mutual information \cite{sibson,verdu} is given in nats by
\begin{equation}\label{eq:sibson-def}
 I_\alpha(\pi):=\inf_{Q_Y} D_\alpha\bigl(P_{XY}\,\|\,\pi\times Q_Y\bigr)
 =\frac{\alpha}{\alpha-1}\log\int_{\mathbb R}
  \left(\int_{I_A}\phi(y-z)^\alpha\,d\pi(z)\right)^{1/\alpha}dy,
\end{equation}
where \(P_{XY}\) is the joint law induced by \(\pi\), the infimum is over output probability laws, and \(D_\alpha\) denotes R\'enyi divergence. For \(\alpha=1\), \(I_1(\pi)=I(X;Y)=h(\phi*\pi)-h(\phi)\) is the continuous extension, where \(h(f)=-\int f\log f\) denotes differential entropy. The \(\alpha\)-order capacity of the peak-constrained channel is
\[
 C_\alpha(A):=\sup_{\pi\in\mathcal P(I_A)} I_\alpha(\pi).
\]
For \(\rho>0\), put \(\alpha=(1+\rho)^{-1}\). Gallager's function \cite{gallager} satisfies \(E_0(\rho,\pi)=\rho I_\alpha(\pi)\); the order \(\alpha=1/2\) corresponds to the cutoff-rate objective. Csisz\'ar \cite{csiszar-cutoff} developed the operational interpretation of generalized cutoff rates and R\'enyi information measures. Orders \(\alpha>1\) are relevant to strong-converse exponents and information-leakage measures \cite{verdu,esposito-gastpar-issa}. Thus changing \(\alpha\) changes the information criterion and, in general, its optimizing input. Our question is whether the geometry of that input nevertheless has a common structure.

For Shannon mutual information, Smith \cite{smith} established finite discreteness and uniqueness, and subsequent work extended discreteness beyond Gaussian noise \cite{tchamkerten}, studied optimal distributions in quadrature, conditionally Gaussian, and vector channels \cite{shamai-bar-david,chan-hranilovic-kschischang,dytso-al-poor-shamai}, and developed characterization and computation methods \cite{huang-meyn}, building on earlier numerical methods for continuous-input channels \cite{chang-davisson}. The first support transitions were studied by Sharma and Shamai \cite{sharma-shamai}; Barletta and Dytso \cite{barletta-dytso} established local persistence away from zero, and Liu, Xu, and Xu \cite{liu-xu-xu} certified the first three transitions.

In the high-amplitude regime, Dytso, Yagli, Poor, and Shamai proved a quadratic upper bound on the support cardinality \cite{dytso-yagli-poor-shamai}, Wang, Barletta, and Dytso established an \(A\sqrt{\log A}\) lower bound \cite{wang-barletta-dytso}, and Firdaus, Barletta, and Dytso recently obtained a rigorous \(A^{4/3}\) lower bound \cite{firdaus-barletta-dytso}, matching the \(4/3\) scaling predicted heuristically in \cite{mattingly,abbott-machta}. A related but distinct problem is the minimum support size of inputs achieving capacity to within a prescribed tolerance, studied by Barletta and Dytso \cite{barletta-dytso-epsilon} using finite Gaussian-mixture approximation results of Ma, Wu, and Yang \cite{ma-wu-yang}. Those bounds concern near-optimal inputs rather than the support of the exact maximizer.

For capacity asymptotics, McKellips' bound \cite{mckellips} and its refinements \cite{thangaraj-etal} determine the leading term up to \(O(1/A)\), while related work on discrete reference priors and boundary-driven low-noise scaling includes Zhang \cite{zhang1994} and Abbott and Machta \cite{abbott-machta}. In \cite{fan-etal}, we established the global Shannon support staircase, the strict direction of every transition, the exact \(4/3\)-power counting law with its prefactor and local profiles (see also Li's concurrent independent heat-flow proof of the Shannon counting law for all amplitudes and of local profiles along saturated amplitudes \cite[Theorem~1 and Corollaries~1--2]{li-2026}), and the half-line equilibrium governing the all-order high-amplitude capacity expansion.

For general positive orders, the R\'enyi capacity and center theory of Nakibo\u{g}lu \cite{nakiboglu} provides a general information-radius and continuity framework. Milanian, Dytso, and Cardone \cite{milanian-dytso-cardone} established estimation-theoretic identities and strict concavity or convexity of the corresponding Gaussian Sibson objectives, and raised the discreteness problem under peak constraints \cite[Section~VI]{milanian-dytso-cardone}. Extending the Shannon theory to general \(\alpha>0\) requires additional estimates: changing the order alters both the response kernel and the exterior growth of the nonlinear potential, so the full-line quadrature and Fourier-tail estimates at \(\alpha=1\) break down for \(\alpha>1\). In the present work we resolve these obstructions across all finite orders \(\alpha>0\). We establish finite discreteness and identify the transition amplitudes as nonintersecting real-analytic curves in the \((A,\alpha)\)-plane, continued without singularities from an integral-free Gaussian quadratic program at \(\alpha=1/2\). In the high-amplitude regime, a rank-shift determinant comparison independent of the constellation size, together with hard-wall quadrature, an exterior sign-controlled witness, and localized Fourier-tail estimates, yields a universal counting law and local support profiles in the rescaled amplitude \(A'=\sqrt{\alpha}\,A\), while a unique half-line equilibrium determines the order-dependent boundary excess governing the capacity expansion.

Write \(\pi_{A,\alpha}\) for the unique maximizer (Section~\ref{sec:variational}) and \(N_\alpha(A)=|\operatorname{supp}\pi_{A,\alpha}|\) for its number of positive-mass atoms; unoccupied contacts of the optimality inequality do not enter this count. At \(\alpha=1\), Theorems~\ref{thm:main}, \ref{thm:sibson-capacity}, and~\ref{thm:sibson-count} recover the Shannon results of \cite{fan-etal}.

\begin{theorem}[All-order discreteness, monotonicity, and analytic threshold curves]\label{thm:main}
For every \(\alpha\in(0,\infty)\) and \(A>0\), the maximizer \(\pi_{A,\alpha}\) of \(I_\alpha\) over \(\mathcal P(I_A)\) is unique, even, purely atomic with finitely many positive-mass atoms, and satisfies \(\pm A\in\operatorname{supp}\pi_{A,\alpha}\). Moreover, for each integer \(n\ge2\) there exists a unique real-analytic function \(a_n:(0,\infty)\to(0,\infty)\) such that, with the convention \(a_1\equiv0\), the following hold for every \(\alpha\in(0,\infty)\):
\begin{enumerate}
\item \(0<a_2(\alpha)<a_3(\alpha)<\cdots\) with \(\lim_{n\to\infty}a_n(\alpha)=\infty\), and
\[
 N_\alpha(A)=n\quad\Longleftrightarrow\quad a_{n-1}(\alpha)<A\le a_n(\alpha).
\]
\item On each open phase region \(\{(A,\alpha)\in(0,\infty)^2:a_{n-1}(\alpha)<A<a_n(\alpha)\}\), the ordered atom locations, their masses, and \(C_\alpha(A)\) are jointly real analytic in \((A,\alpha)\). Along each threshold curve \(A=a_n(\alpha)\), the ordered locations and masses of the \(n\) occupied atoms are real analytic in \(\alpha\).
\item At fixed \(\alpha\), as \(A\) crosses \(a_n(\alpha)\) upward: when \(n\) is even, the origin is an unoccupied nondegenerate maximum at \(a_n(\alpha)\) and acquires positive mass linearly in \(A-a_n(\alpha)\) to its right; when \(n\) is odd, the occupied central atom is a nondegenerate quartic maximum at \(a_n(\alpha)\) and splits into a symmetric pair whose squared radius grows linearly in \(A-a_n(\alpha)\) to its right.
\item For every fixed \(\alpha\in(0,\infty)\), the capacity \(A\mapsto C_\alpha(A)\) is continuously differentiable on \((0,\infty)\), and at every threshold \(a_n(\alpha)\) its one-sided second derivatives along the adjacent open phases satisfy the strict upward jump
\[
 \partial_A^2 C_\alpha\bigl(a_n(\alpha)+\bigr)>\partial_A^2 C_\alpha\bigl(a_n(\alpha)-\bigr).
\]
\end{enumerate}
\end{theorem}

The key mechanism behind Theorem~\ref{thm:main} is a pair of exact kernel identities (Lemma~\ref{lem:identities}) valid for every \(\alpha>0\)—expressing the common-height shift through occupied value columns and the row derivative \(j_\alpha'\) through occupied first-derivative columns—combined with Karlin's multiplicity variation-diminishing property. These identities allow us to deform the physical amplitude derivative at every critical point into an interpolation residual whose sign is fixed by its zero budget and exterior sign, proving that every threshold curve is crossed strictly in the increasing-cardinality direction for every \(\alpha>0\), without any sign assumption on \(a_n'(\alpha)\).

Because the threshold curves \(a_n(\alpha)\) are globally nonsingular and real analytic on \((0,\infty)\), any tractable order \(\alpha\) can serve as an exact anchor for continuation to Shannon \(\alpha=1\). At \(\alpha=1/2\), the Gaussian integral in~\eqref{eq:sibson-def} evaluates in closed form, eliminating all output integrals and all atom weights.

\begin{theorem}[Explicit \(\alpha=1/2\) reduction and cross-order continuation]\label{thm:half-continuation}
At \(\alpha=1/2\), for any \(n\)-point symmetric support \(x=(x_1,\dots,x_n)\) with \(-A=x_1<\cdots<x_n=A\), define the strictly positive definite \(n\times n\) matrix \(R(x)_{ij}=\exp(-(x_i-x_j)^2/8)\) and the potential \(W(x;t)=\sum_{i=1}^n p_i\exp(-(t-x_i)^2/8)\).
\begin{enumerate}
\item On any optimal \(n\)-point support at \(\alpha=1/2\), the probability vector and capacity are given in closed form by
\[
 p=\frac{R(x)^{-1}\mathbf 1}{\mathbf 1^\top R(x)^{-1}\mathbf 1},\qquad
 C_{1/2}(A)=\log\bigl(\mathbf 1^\top R(x)^{-1}\mathbf 1\bigr).
\]
In particular, the first two thresholds at \(\alpha=1/2\) are given explicitly by
\[
 a_2(1/2)=2\sqrt{2\log(1/t_*)}\approx2.20795,\qquad
 a_3(1/2)=2\sqrt{2\log(1/t_2)}\approx3.92829,
\]
where \(t_*\in(0,1)\) is the unique positive root of \(t^3+t^2+t=1\) and \(t_2\in(0,t_*)\) is the unique root of \(2t(2\log(1/t)-1)-1+t+t^2+t^3=0\).
\item For every integer \(n\ge2\), the critical stationarity system \(F_n(z,A,\alpha)=0\) (encoding the interior stationarity equations and the single center equality of Lemma~\ref{lem:center-test}) has an invertible Jacobian \(D_{(z,A)}F_n\) at every \(\alpha\in(0,\infty)\). Consequently, the unique threshold curve \((z(\alpha),a_n(\alpha))\) solves the nonsingular ordinary differential equation
\[
 \frac{d}{d\alpha}\begin{pmatrix}z\\ A\end{pmatrix}
 =-\bigl[D_{(z,A)}F_n(z,A,\alpha)\bigr]^{-1}\partial_\alpha F_n(z,A,\alpha)
\]
globally on \((0,\infty)\), transporting the integral-free \(\alpha=1/2\) critical constellation analytically to the Shannon threshold \(a_n(1)\) without encountering real singularities. Likewise, for any fixed \(u\in(0,1)\), the interior path \(A(\alpha)=(1-u)a_{n-1}(\alpha)+u a_n(\alpha)\) carries the optimal \(n\)-point law analytically across \((0,\infty)\).
\end{enumerate}
\end{theorem}

For the high-amplitude regime \(A\to\infty\), it is convenient to rescale to unit Gaussian variance by setting \(A'=\sqrt\alpha\,A\), writing \(g_{A,\alpha}(y')=(\phi*\tilde\pi_{A,\alpha})(y')\) for the convolution of the rescaled optimizer \(\tilde\pi_{A,\alpha}(E)=\pi_{A,\alpha}(\alpha^{-1/2}E)\) on \([-A',A']\), and defining the normalization scale
\[
 M_{A,\alpha}:=\begin{cases}
 \left(\displaystyle\int_{\mathbb R}g_{A,\alpha}(y')^{1/\alpha}\,dy'\right)^{\frac{\alpha}{\alpha-1}},&\alpha\ne1,\\[2.5ex]
 e^{h(g_{A,1})},&\alpha=1,
 \end{cases}
\]
together with \(\mu_{A,\alpha}:=M_{A,\alpha}\tilde\pi_{A,\alpha}\), \(F:=H\mu_{A,\alpha}\), and \(U_\alpha:=H(\Phi_\alpha(F))\), where \(Hh=\phi*h\) and
\[
 \Phi_\alpha(v):=\begin{cases}
 \dfrac{\alpha}{\alpha-1}\bigl(1-v^{1/\alpha-1}\bigr),&\alpha\ne1,\\[1.5ex]
 \log v,&\alpha=1.
 \end{cases}
\]
Define the boundary-shifted measure \(\tilde\mu_{A,\alpha}(E):=\mu_{A,\alpha}(A'-E)\) on \([0,2A']\), with \(F_{A,\alpha}=H\tilde\mu_{A,\alpha}\) and \(U_{A,\alpha}=H(\Phi_\alpha(F_{A,\alpha}))\). Let \(P_\alpha(v):=\frac{\alpha}{\alpha-1}(v-1)-\frac{\alpha^2}{\alpha-1}(v^{1/\alpha}-1)\) and \(\widetilde P_\alpha(v):=P_\alpha(v)-\alpha\) (extending continuously at \(\alpha=1\) to \(v\log v-v+1\) and \(v\log v-v\)).

\begin{theorem}[All-order half-line equilibrium and capacity asymptotics]\label{thm:sibson-capacity}
Fix \(\alpha\in(0,\infty)\). There exists a unique positive Radon measure \(\mu_{\infty,\alpha}\) supported on \([0,\infty)\) with uniformly bounded mass on unit intervals such that \(F_{\infty,\alpha}=H\mu_{\infty,\alpha}\) and \(U_{\infty,\alpha}=H(\Phi_\alpha(F_{\infty,\alpha}))\) satisfy \(F_{\infty,\alpha}(y)\le C_0 e^{-y^2/2}\) for \(y<0\), \(F_{\infty,\alpha}-1\in L^1([0,\infty))\) (in fact \(|F_{\infty,\alpha}(y)-1|\le C_0 e^{-c_0 y^{2/3}}\) for \(y\ge0\), with constants \(C_0,c_0>0\) depending only on \(\alpha\)), and the half-line optimality conditions \(U_{\infty,\alpha}(s)\ge0\) on \([0,\infty)\) with \(U_{\infty,\alpha}=0\) on \(\operatorname{supp}\mu_{\infty,\alpha}\). As \(A\to\infty\), \(\tilde\mu_{A,\alpha}\) converges vaguely to \(\mu_{\infty,\alpha}\), and \(F_{A,\alpha}\to F_{\infty,\alpha}\), \(U_{A,\alpha}\to U_{\infty,\alpha}\) in \(C^\infty_{\mathrm{loc}}(\mathbb R)\). The limit \(\mu_{\infty,\alpha}\) is purely atomic with infinite discrete support \(0=s_0<s_1<s_2<\cdots\to\infty\) and satisfies the exact boundary-layer sum rule
\[
 \mu_{\infty,\alpha}(\{0\})\,U_{\infty,\alpha}'(0)=\alpha.
\]
Define the boundary excess length
\[
 \alpha_*(\alpha):=\int_{-\infty}^0 F_{\infty,\alpha}(y)\,dy
 +\int_0^\infty\bigl(F_{\infty,\alpha}(y)-1\bigr)\,dy.
\]
Equivalently, \(\mu_{\infty,\alpha}\) uniquely minimizes the convex half-line functional
\[
 \mathcal B_\alpha(\mu):=\int_0^\infty P_\alpha(H\mu)\,dy+
 \int_{-\infty}^0 \widetilde P_\alpha(H\mu)\,dy
\]
over positive Radon measures on \([0,\infty)\) with uniformly bounded unit-interval mass satisfying
\[
 \int_0^\infty P_\alpha(H\mu)\,dy<\infty.
\]
Moreover,
\[
 \alpha_*(\alpha)=-\alpha^{-1}\min_\mu\mathcal B_\alpha(\mu)>
 -\alpha^{-1}\mathcal B_\alpha(\mathbf 1_{[0,\infty)}\,dx).
\]
There exist constants \(c_\alpha,c_\alpha'>0\) depending only on \(\alpha\) such that as \(A\to\infty\),
\begin{align*}
 M_{A,\alpha}&=2\bigl(\sqrt\alpha\,A+\alpha_*(\alpha)\bigr)+O_\alpha\!\left(e^{-c_\alpha A^{2/3}}\right),\\
 C_\alpha(A)&=\log\!\left(\frac{2\bigl(\sqrt\alpha\,A+\alpha_*(\alpha)\bigr)}{\sqrt{2\pi}\,\alpha^{\frac{\alpha}{2(\alpha-1)}}}\right)+O_\alpha\!\left(e^{-c_\alpha A^{2/3}}\right),
\end{align*}
with \(\alpha^{\frac{\alpha}{2(\alpha-1)}}\) understood as \(e^{1/2}\) at \(\alpha=1\), and for the amplitude derivative,
\[
 \partial_A C_\alpha(A)=\frac{\sqrt\alpha}{\sqrt\alpha\,A+\alpha_*(\alpha)}+O_\alpha\!\left(e^{-c_\alpha' A^{2/3}}\right).
\]
\end{theorem}

\begin{theorem}[Universal high-amplitude support counting law]\label{thm:sibson-count}
Set \(c_*=(3/(16\pi^2))^{1/3}\), and for the positive support points define the rescaled counting measure on \([0,1]\)
\[
 \rho_{A,\alpha}:=A^{-4/3}\sum_{\substack{x\in\operatorname{supp}\pi_{A,\alpha}\\x>0}}\delta_{\,1-x/A}.
\]
For every \(\alpha\in(0,\infty)\), as \(A\to\infty\) (including along threshold sequences),
\[
 \rho_{A,\alpha}\ \Longrightarrow\ c_*\alpha^{2/3}d^{1/3}\,dd,\qquad
 \frac{N_\alpha(A)}{A^{4/3}}\longrightarrow\frac32 c_*\alpha^{2/3}.
\]
Moreover, for occupied \(x=x(A)>0\) with \(1-x/A\to d\in(0,1)\) and \(s=A-x\), either adjacent spacing \(g\) and the atom mass satisfy
\[
 g\sim\frac{1}{c_*\alpha^{2/3}s^{1/3}},\qquad
 \pi_{A,\alpha}(\{x\})\sim\frac{1}{2A c_*\alpha^{2/3}s^{1/3}}.
\]
In particular, the threshold curves satisfy \(a_n(\alpha)\sim\alpha^{-1/2}\bigl(2n/(3c_*)\bigr)^{3/4}\) as \(n\to\infty\) for every fixed \(\alpha\in(0,\infty)\).
\end{theorem}

In the rescaled amplitude \(A'=\sqrt{\alpha}\,A\), Theorem~\ref{thm:sibson-count} states that the positive support counting measures share the order-independent limit
\[
 (\sqrt{\alpha}\,A)^{-4/3}
 \sum_{\substack{x\in\operatorname{supp}\pi_{A,\alpha}\\ x>0}}
       \delta_{\,1-x/A}
 \ \Longrightarrow\ c_*d^{1/3}\,dd,
\]
and in particular \(a_n(\alpha)/a_n(1)\to\alpha^{-1/2}\) as \(n\to\infty\) for each fixed \(\alpha>0\), while the finite-amplitude constellations and the boundary excess \(\alpha_*(\alpha)\) are determined by the corresponding order-dependent optimality equations.

The paper is organized as follows. Sections~\ref{sec:variational}--\ref{sec:global} establish the variational formulation, all-order kernel identities, variation diminution, response homotopy, and global analyticity of the threshold curves, treating the nonconstant row normalizer and the removable singularity at \(\alpha=1\). Section~\ref{sec:half} develops the integral-free matrix representation at \(\alpha=1/2\) and its nonsingular continuation across orders. Section~\ref{sec:seed-capacity} proves interior flatness and the half-line equilibrium theory underlying Theorem~\ref{thm:sibson-capacity}. Finally, Section~\ref{sec:sibson-count} proves Theorem~\ref{thm:sibson-count} for \(\alpha\ne1\) via the rank-shift determinant comparison, hard-wall quadrature with a sign-controlled exterior witness, and localized Fourier contact analysis (the Shannon case \(\alpha=1\) is proved in~\cite{fan-etal}).

\section{Variational structure, kernel identities, and finite discreteness}\label{sec:variational}

For \(x,y\in\mathbb R\), write the Gaussian likelihood ratio as \(\ell_x(y)=\exp(xy-x^2/2)=\phi(y-x)/\phi(y)\). Given \(\pi\in\mathcal P(I_A)\) and \(\alpha\in(0,\infty)\), set
\[
 m_\alpha(y):=\int_{I_A}\ell_z(y)^\alpha\,d\pi(z),\qquad
 T_\alpha(\pi):=\int_{\mathbb R} m_\alpha(y)^{1/\alpha}\,d\gamma(y).
\]
Factoring \(\phi(y-z)^\alpha=\phi(y)^\alpha\ell_z(y)^\alpha\) in~\eqref{eq:sibson-def} gives \(I_\alpha(\pi)=\frac{\alpha}{\alpha-1}\log T_\alpha(\pi)\) for \(\alpha\ne1\). Introduce the surrogate functional
\[
 V_\alpha(\pi):=\begin{cases}
 \dfrac{\alpha}{\alpha-1}\bigl(T_\alpha(\pi)-1\bigr),&\alpha\in(0,\infty)\setminus\{1\},\\[2ex]
 \dfrac12\displaystyle\int_{I_A} z^2\,d\pi(z)-\int_{\mathbb R} m_1(y)\log m_1(y)\,d\gamma(y),&\alpha=1.
 \end{cases}
\]
Note that for \(\alpha=1\), \(f_\pi(y)=\phi(y)m_1(y)\) is the output density and \(V_1(\pi)=I_1(\pi)=h(f_\pi)-h(\phi)\). Moreover, since \(\ell_z(y)^\alpha\le e^{\alpha A|y|}\) and \(\ell_z(y)^\alpha\ge e^{-\alpha A|y|-\alpha A^2/2}\) uniformly on \(I_A\), the integrand \(m_\alpha(y)^{1/\alpha}\) is dominated by \(e^{A|y|}\), which is \(\gamma\)-integrable. Differentiating \(T_\alpha(\pi)\) in \(\alpha\) at \(\alpha=1\) via dominated convergence gives
\[
 \left.\partial_\alpha T_\alpha(\pi)\right|_{\alpha=1}
 =\int_{\mathbb R}\left(-m_1(y)\log m_1(y)+\int_{I_A}\ell_z(y)\log\ell_z(y)\,d\pi(z)\right)d\gamma(y)
 =I_1(\pi),
\]
using \(\int\ell_z(y)\log\ell_z(y)\,d\gamma(y)=z^2/2\). Thus both \(V_\alpha(\pi)\) and \(I_\alpha(\pi)\) are continuous across \(\alpha=1\), and for \(\alpha\ne1\) we have \(I_\alpha=\frac{\alpha}{\alpha-1}\log(1+\frac{\alpha-1}{\alpha}V_\alpha)\) with \(\frac{dI_\alpha}{dV_\alpha}=T_\alpha^{-1}>0\). Maximizing \(I_\alpha\) over \(\mathcal P(I_A)\) is therefore equivalent to maximizing \(V_\alpha\).

\begin{lemma}[Existence, uniqueness, and symmetry]\label{lem:exist-unique}
For every \(\alpha\in(0,\infty)\) and \(A>0\), \(V_\alpha\) is weakly continuous and strictly concave on \(\mathcal P(I_A)\). Consequently, \(I_\alpha\) admits a unique maximizer \(\pi_{A,\alpha}\in\mathcal P(I_A)\), which is symmetric about the origin.
\end{lemma}
\begin{proof}
For \(\pi_k\Rightarrow\pi\) weakly on the compact interval \(I_A\), \(m_{\alpha,k}(y)\to m_\alpha(y)\) pointwise with the uniform \(\gamma\)-integrable bound \(m_{\alpha,k}(y)^{1/\alpha}\le e^{A|y|}\) (and \(|m_{1,k}\log m_{1,k}|\le C_A(1+|y|)e^{A|y|}\) at \(\alpha=1\)), so dominated convergence gives weak continuity of \(V_\alpha\). Compactness of \(\mathcal P(I_A)\) yields existence of a maximizer.

For strict concavity, note first that the map \(\pi\mapsto m_\alpha\) is injective on \(\mathcal P(I_A)\): indeed, \(m_\alpha(y)=\int_{I_A}e^{\alpha y z}\,e^{-\alpha z^2/2}\,d\pi(z)\) is the bilateral Laplace transform of the finite measure \(e^{-\alpha z^2/2}\,d\pi(z)\) evaluated at \(\alpha y\), which uniquely determines \(\pi\) for every \(\alpha>0\). For \(\alpha>1\), \(u\mapsto u^{1/\alpha}\) is strictly concave and \(\frac{\alpha}{\alpha-1}>0\); for \(0<\alpha<1\), \(u\mapsto u^{1/\alpha}\) is strictly convex and \(\frac{\alpha}{\alpha-1}<0\); for \(\alpha=1\), \(u\mapsto -u\log u\) is strictly concave. In every case, for distinct \(\pi_0,\pi_1\in\mathcal P(I_A)\) the continuous functions \(m_\alpha(\pi_0)\) and \(m_\alpha(\pi_1)\) differ on a nonempty open set, proving strict concavity of \(V_\alpha\) and hence uniqueness of \(\pi_{A,\alpha}\) (cf.~\cite[Proposition~3]{milanian-dytso-cardone} for strict concavity and convexity of the corresponding Sibson objective). Reflection invariance of \(I_A\) and \(\gamma\) then forces \(\pi_{A,\alpha}\) to be even.
\end{proof}

Fix \(\pi\in\mathcal P(I_A)\) and \(\alpha\in(0,\infty)\). Define the tilted normalizing function \(S_\alpha\), the row function \(j_\alpha\), and the symmetric response kernel \(K_\alpha\) by
\begin{align}
 S_\alpha(x)&:=\int_{\mathbb R}\ell_x(y)^\alpha\,m_\alpha(y)^{1/\alpha-1}\,d\gamma(y),\nonumber\\
 j_\alpha(x)&:=\begin{cases}
 \dfrac{S_\alpha(x)-1}{\alpha-1},&\alpha\ne1,\\[1.5ex]
 \dfrac{x^2}{2}-\displaystyle\int_{\mathbb R}\ell_x(y)\log m_1(y)\,d\gamma(y),&\alpha=1,
 \end{cases}\label{eq:row-kernel}\\
 K_\alpha(x,z)&:=\frac{1}{\alpha}\int_{\mathbb R}
  \ell_x(y)^\alpha\,\ell_z(y)^\alpha\,m_\alpha(y)^{1/\alpha-2}\,d\gamma(y).\nonumber
\end{align}
Notice that \(S_1(x)\equiv1\), \(j_1(x)=D(\mathcal N(x,1)\|\phi m_1)\), and \(K_1(x,z)=\int\ell_x\ell_z m_1^{-1}\,d\gamma\). By dominated convergence (using \(e^{-\alpha A|y|-\alpha A^2/2}\le m_\alpha(y)\le e^{\alpha A|y|}\)), \(S_\alpha\) and \(j_\alpha\) extend to entire functions of \(x\in\mathbb C\), and for any signed perturbation \(\delta\pi=\pi'-\pi\) with \(\pi'\in\mathcal P(I_A)\), differentiating along \((1-\varepsilon)\pi+\varepsilon\pi'\) gives
\begin{equation}\label{eq:first-var}
\begin{aligned}
 \left.\frac{d}{d\varepsilon}V_\alpha(\pi+\varepsilon\delta\pi)\right|_{\varepsilon=0}
 &=\int_{I_A} j_\alpha(x)\,d(\delta\pi)(x),\\
 \left.\frac{d}{d\varepsilon}j_{\alpha,\pi+\varepsilon\delta\pi}(x)\right|_{\varepsilon=0}
 &=-\int_{I_A} K_\alpha(x,z)\,d(\delta\pi)(z).
\end{aligned}
\end{equation}
By concavity of \(V_\alpha\) and continuity of \(j_\alpha\), \(\pi\in\mathcal P(I_A)\) maximizes \(I_\alpha\) if and only if there exists \(c\in\mathbb R\) (necessarily \(c=\int j_\alpha\,d\pi=V_\alpha(\pi)/\alpha\)) such that
\begin{equation}\label{eq:kkt}
 j_\alpha(x)\le c\quad(x\in I_A),\qquad j_\alpha(x)=c\quad(x\in\operatorname{supp}\pi).
\end{equation}

\begin{lemma}[All-order kernel identities and posterior slope]\label{lem:identities}
For every \(\alpha\in(0,\infty)\), every \(\pi\in\mathcal P(I_A)\), and every \(x\in\mathbb R\),
\begin{equation}\label{eq:two-identities}
 \int_{I_A} K_\alpha(x,z)\,d\pi(z)=\frac{S_\alpha(x)}{\alpha},\qquad
 \int_{I_A}\partial_z K_\alpha(x,z)\,d\pi(z)=j_\alpha'(x).
\end{equation}
Let \(\rho_x\) be the probability measure on \(\mathbb R\) with density \(\ell_x^\alpha m_\alpha^{1/\alpha-1}/S_\alpha(x)\) relative to \(\gamma\), and set
\[
 b_\alpha(y):=\frac{\int_{I_A}z\ell_z(y)^\alpha\,d\pi(z)}{m_\alpha(y)}.
\]
Then
\begin{equation}\label{eq:slope}
 j_\alpha'(x)=\alpha\,S_\alpha(x)\bigl(x-\mathbb E_{\rho_x}[b_\alpha(Y)]\bigr).
\end{equation}
\end{lemma}
\begin{proof}
The first identity in~\eqref{eq:two-identities} follows immediately by integrating \(K_\alpha(x,z)\) against \(d\pi(z)\) and using \(\int\ell_z^\alpha\,d\pi(z)=m_\alpha\). For~\eqref{eq:slope} and the second identity, note that \(\partial_y(\ell_x(y)^\alpha\phi(y))=(\alpha x-y)\ell_x(y)^\alpha\phi(y)\) and \(\partial_y m_\alpha(y)=\alpha b_\alpha(y)m_\alpha(y)\). Since \(\ell_x(y)^\alpha\phi(y)m_\alpha(y)^{1/\alpha-1}\) decays like \(e^{-y^2/2+O(|y|)}\), integration by parts gives
\begin{align*}
 &\int_{\mathbb R}(\alpha x-y)\ell_x(y)^\alpha m_\alpha(y)^{1/\alpha-1}\,d\gamma(y)\\
 &\qquad=(\alpha-1)\int_{\mathbb R}\ell_x(y)^\alpha
 m_\alpha(y)^{1/\alpha-1}b_\alpha(y)\,d\gamma(y),
\end{align*}
which rearranges to
\begin{equation}\label{eq:rho-mean}
 \mathbb E_{\rho_x}[Y]=\alpha x+(1-\alpha)\mathbb E_{\rho_x}[b_\alpha(Y)].
\end{equation}
For \(\alpha\ne1\), differentiating \(S_\alpha(x)\) under the integral sign using \(\partial_x(\ell_x(y)^\alpha)=\alpha(y-x)\ell_x(y)^\alpha\) gives
\[
 j_\alpha'(x)=\frac{S_\alpha'(x)}{\alpha-1}
 =\frac{\alpha}{\alpha-1}S_\alpha(x)\bigl(\mathbb E_{\rho_x}[Y]-x\bigr)
 =\alpha\,S_\alpha(x)\bigl(x-\mathbb E_{\rho_x}[b_\alpha(Y)]\bigr),
\]
where the last equality substitutes~\eqref{eq:rho-mean}; at \(\alpha=1\), differentiating \(j_1(x)\) directly gives \(j_1'(x)=x-\mathbb E_{\rho_x}[b_1(Y)]\), so~\eqref{eq:slope} holds for all \(\alpha>0\). Finally, differentiating \(K_\alpha(x,z)\) in \(z\) using \(\partial_z(\ell_z(y)^\alpha)=\alpha(y-z)\ell_z(y)^\alpha\) and integrating against \(d\pi(z)\) yields
\begin{align*}
 \int_{I_A}\partial_z K_\alpha(x,z)\,d\pi(z)
 &=S_\alpha(x)\bigl(\mathbb E_{\rho_x}[Y]-\mathbb E_{\rho_x}[b_\alpha(Y)]\bigr)\\
 &=\alpha S_\alpha(x)\bigl(x-\mathbb E_{\rho_x}[b_\alpha(Y)]\bigr)=j_\alpha'(x),
\end{align*}
again by~\eqref{eq:rho-mean}.
\end{proof}

\begin{proposition}[Finite discreteness and endpoint occupation]\label{prop:discrete}
For every \(\alpha\in(0,\infty)\) and \(A>0\), the maximizer \(\pi_{A,\alpha}\) is purely atomic with finitely many support points, and both endpoints \(\pm A\) belong to \(\operatorname{supp}\pi_{A,\alpha}\).
\end{proposition}
\begin{proof}
Any point mass \(\delta_{x_0}\) gives \(T_\alpha(\delta_{x_0})=1\) and \(V_\alpha(\delta_{x_0})=0\). By strict concavity of \(V_\alpha\) (Lemma~\ref{lem:exist-unique}), the binary mixture \(\frac12(\delta_{-A}+\delta_A)\) has strictly positive objective \(V_\alpha>0\), so \(\pi_{A,\alpha}\) cannot be a single point mass. Let \(r_{\max}=\max(\operatorname{supp}\pi_{A,\alpha})\in(0,A]\). Because \(\pi_{A,\alpha}\) is nondegenerate and supported on \([-r_{\max},r_{\max}]\), we have \(b_\alpha(y)<r_{\max}\) strictly for every \(y\in\mathbb R\). Since \(S_\alpha(x)>0\) everywhere,~\eqref{eq:slope} implies \(j_\alpha'(x)>0\) for all \(x\ge r_{\max}\). In particular, if \(r_{\max}<A\), then \(j_\alpha(A)>j_\alpha(r_{\max})\), contradicting~\eqref{eq:kkt}. Hence \(r_{\max}=A\), and by symmetry \(\pm A\in\operatorname{supp}\pi_{A,\alpha}\). Moreover, \(j_\alpha'(A)>0\) forces the entire function \(j_\alpha\) to be nonconstant; its level set \(\{x\in I_A:j_\alpha(x)=c\}\) is therefore finite, so \(\operatorname{supp}\pi_{A,\alpha}\) is finite.
\end{proof}

\section{Variation diminution and the single-center global criterion}\label{sec:center}

We next bound the real zeros of \(j_\alpha'\) and \(j_\alpha-c\) for any finite-support input, reducing the global optimality inequality~\eqref{eq:kkt} on \([-A,A]\) to a single scalar sign at the origin.

\begin{lemma}[Multiplicity zero budget]\label{lem:zero-budget}
Let \(\alpha\in(0,\infty)\), and let \(\pi=\sum_{i=1}^n p_i\delta_{x_i}\) be a probability measure with \(n\ge2\) distinct atoms \(x_1<\cdots<x_n\) and positive masses \(p_i>0\). Then, counting real zeros with multiplicity,
\begin{equation}\label{eq:zero-budget}
 \#_{\mathrm{mult}}\{j_\alpha'=0\}\le 2n-1,\qquad
 \#_{\mathrm{mult}}\{j_\alpha=c\}\le 2n\quad(c\in\mathbb R).
\end{equation}
\end{lemma}
\begin{proof}
The second identity in~\eqref{eq:two-identities} gives
\[
 j_\alpha'(x)=e^{-\alpha x^2/2}
 \int_{\mathbb R}e^{\alpha xy}
 \frac{\sum_{i=1}^n p_i(y-x_i)e^{\alpha(x_i y-x_i^2/2)}}
      {m_\alpha(y)^{2-1/\alpha}}\,d\gamma(y).
\]
The numerator is a nonzero exponential polynomial with \(n\) distinct exponents and coefficients of degree one, hence has at most \(2n-1\) real zeros counted with multiplicity. The strictly positive denominator does not change its sign variation. The multiplicity variation-diminishing argument for the bilateral Laplace transform, as in \cite[Section~2.1]{fan-etal} (see also \cite{karlin}), bounds the zeros of \(j_\alpha'\) by that same number: an excess of zeros would give an exponential-polynomial test orthogonal to the source and having its sign changes, a contradiction. This argument applies unchanged to the scaled exponents \(\alpha x_i\), since \(\alpha>0\), and all relevant integrals are finite by Gaussian domination. Rolle's theorem gives the bound on \(j_\alpha-c\).
\end{proof}

Call an even finite-support law \(\pi\in\mathcal P(I_A)\) with \(n\ge2\) distinct positive-mass atoms \emph{stationary} (at order \(\alpha\)) if \(\pm A\in\operatorname{supp}\pi\), all atoms share a common row height \(j_\alpha(x_i)=j_\alpha(A)\), and \(j_\alpha'(x_i)=0\) at every interior atom \(x_i\in(-A,A)\). For a stationary law, define the scalar center test
\begin{equation}\label{eq:center-test}
 E_\alpha(\pi):=\begin{cases}
 j_\alpha(0)-j_\alpha(A),&n\text{ even},\\
 j_\alpha''(0),&n\text{ odd}.
 \end{cases}
\end{equation}

\begin{lemma}[Single-center global optimality criterion]\label{lem:center-test}
Fix \(\alpha\in(0,\infty)\) and \(A>0\). A stationary law \(\pi\) with \(n\ge2\) atoms maximizes \(I_\alpha\) over \(\mathcal P(I_A)\) if and only if \(E_\alpha(\pi)\le0\). Specifically:
\begin{enumerate}
\item If \(E_\alpha(\pi)<0\), then the only contacts \(\{x\in I_A:j_\alpha(x)=j_\alpha(A)\}\) are the \(n\) occupied atoms, and every interior atom is a nondegenerate quadratic maximum (\(j_\alpha''(x_i)<0\)).
\item If \(E_\alpha(\pi)=0\) and \(n\) is even, the origin is the unique additional contact and is an unoccupied nondegenerate quadratic maximum (\(j_\alpha''(0)<0\)), while every occupied interior atom satisfies \(j_\alpha''(x_i)<0\).
\item If \(E_\alpha(\pi)=0\) and \(n\) is odd, there are no additional contacts, the occupied center is a nondegenerate quartic maximum (\(j_\alpha''(0)=0,\ j_\alpha^{(4)}(0)<0\)), and every nonzero occupied interior atom satisfies \(j_\alpha''(x_i)<0\).
\end{enumerate}
\end{lemma}
\begin{proof}
As in the Shannon zero-count argument \cite[Section~2.1]{fan-etal}, divide \(j_\alpha(x)-j_\alpha(A)\) by the even polynomial
\[
 P(x)=(x^2-A^2)\prod_{0<x_i<A}(x^2-x_i^2)^2
 \begin{cases}1,&n\text{ even},\\ x^2,&n\text{ odd}.\end{cases}
\]
The quotient \(Q\) is even and entire by the stationarity conditions. It has at most two real zeros, counted with multiplicity, by Lemma~\ref{lem:zero-budget}; moreover \(Q(A)>0\) by~\eqref{eq:slope}, and \(Q(0)\) has the sign of \(-E_\alpha(\pi)\), including zero. If \(E_\alpha>0\), the KKT condition fails at or near zero. Otherwise, evenness and the two-zero budget imply \(Q>0\) throughout \([-A,A]\), except for a double zero at the origin when \(E_\alpha=0\): a positive interior root would force either a pair of crossings or a tangency on the positive half, and hence at least four zeros by symmetry. Since \(P<0\) between its prescribed zeros in the input interval, this yields the KKT condition and the asserted contact multiplicities. The only all-order inputs are the zero budget and the endpoint slope, both established above.
\end{proof}

\section{Analytic continuation and the crossing direction}\label{sec:crossing}

We now show that at every critical law (a maximizer with \(E_\alpha=0\)), the old stationary branch continues analytically in \((A,\alpha)\) and its center test \(E_\alpha\) crosses zero strictly upward as \(A\) increases.

\subsection{Hessian nondegeneracy and joint analyticity}

Let \(\pi\) be a stationary maximizer at \((A,\alpha)\) with \(n\) atoms \(-A=x_1<\cdots<x_n=A\) and masses \(p_1,\dots,p_n>0\). For any affine perturbation \((\dot p_i,\dot x_i)\) with \(\sum_i\dot p_i=0\) and \(\dot x_1=\dot x_n=0\), differentiating~\eqref{eq:first-var} gives the negative Hessian of \(V_\alpha\):
\begin{equation}\label{eq:hessian}
 -\delta^2 V_\alpha
 =\frac{1}{\alpha}\int_{\mathbb R}\bigl(\dot m_\alpha\bigr)^2 m_\alpha^{1/\alpha-2}\,d\gamma
  -\sum_{-A<x_i<A} p_i j_\alpha''(x_i)\,\dot x_i^2,
\end{equation}
where \(\dot m_\alpha(y)=\sum_{i=1}^n\bigl[\dot p_i+\alpha p_i\dot x_i(y-x_i)\bigr]\ell_{x_i}(y)^\alpha\). The mixed terms \(2\dot p_i\dot x_i j_\alpha'(x_i)\) vanish by stationarity. Since \(j_\alpha''(x_i)\le0\) at every interior atom of a maximizer and the exponential polynomials \(\{\ell_{x_i}^\alpha,(y-x_i)\ell_{x_i}^\alpha\}\) are linearly independent, the negative Hessian~\eqref{eq:hessian} is strictly positive definite on the tangent space of fixed-endpoint perturbations, including at a quartic center where \(j_\alpha''(0)=0\). On the subspace of even inputs, let \(z\) collect the independent finite-dimensional coordinates: the positive interior node locations \(0<x_{j_1}<\cdots<x_{j_m}<A\) and the independent masses (all positive interior masses, together with \(p_0=\pi\{0\}\) when \(n\) is odd, with the endpoint mass \(p_E=\pi\{A\}=\pi\{-A\}\) fixed by normalization). Then the stationarity map \(\nabla_z V_\alpha=0\) has an invertible Jacobian \(D_z^2 V_\alpha\).

\begin{lemma}[Joint complex analyticity in \((A,\alpha)\) and transition coordinates]\label{lem:analyticity}
Near any stationary maximizer at \((A_0,\alpha_0)\in(0,\infty)^2\), the objective \(V_\alpha\) and the row function \(j_\alpha\) are jointly real analytic in \((A,\alpha,z)\), as well as in the enlarged transition coordinates \((A,\alpha,z,r)\) of Section~\ref{sec:global} (adding a small signed central mass \(r\) at a birth, or replacing a central atom by a symmetric pair at \(\pm\sqrt r\) at a split).
\end{lemma}
\begin{proof}
At the real base point, \(p_E>0\), \(\alpha_0>0\), and all interior atoms are strictly separated from \(\pm A_0\). Choose a small connected complex neighborhood \(\Omega\) of the base parameters on which \(\operatorname{Re}\alpha\ge\alpha_0/2>0\), \(\operatorname{Re}p_E>0\), and the real parts of the effective endpoint exponents \(\pm\alpha A\) remain separated from those of the interior terms by at least \(\delta_0>0\). For \(y\ge Y_0\) sufficiently large, the right-endpoint term \(p_E\ell_A(y)^\alpha\) dominates all other terms in \(m_\alpha(y)\) uniformly on \(\Omega\): \(|m_\alpha(y)/(p_E\ell_A(y)^\alpha)-1|\le1/2\), and symmetrically \(|m_\alpha(y)/(p_E\ell_{-A}(y)^\alpha)-1|\le1/2\) for \(y\le -Y_0\). Hence the tail branches
\[
 \log m_\alpha(y)=\log p_E+\alpha(Ay-A^2/2)+\log\frac{m_\alpha(y)}{p_E\ell_A(y)^\alpha}\qquad(y\ge Y_0)
\]
and its left-tail counterpart (\(y\le -Y_0\)) are single-valued and holomorphic on \(\Omega\) with \(|\log m_\alpha(y)|\le C(1+|y|)\). On \([-Y_0,Y_0]\), \(m_\alpha(y)>0\) at the real base point; shrinking \(\Omega\) ensures \(\operatorname{Re}m_\alpha(y)>0\) uniformly on \([-Y_0,Y_0]\times\Omega\), so the principal branch of \(\log m_\alpha(y)\) is holomorphic there and agrees with both tail branches at \(\pm Y_0\) by connectedness of \(\Omega\) and agreement at the real base point. Therefore \(m_\alpha(y)^{1/\alpha}=\exp(\alpha^{-1}\log m_\alpha(y))\) and \(m_\alpha(y)^{1/\alpha-1}\) are holomorphic on \(\Omega\) with uniform growth \(O(e^{C|y|})\). By Morera's theorem and Fubini, \(T_\alpha\) and \(S_\alpha(x)\) are holomorphic on \(\Omega\). Because \(T_1\equiv1\) and \(S_1(x)\equiv1\), the quotients \(V_\alpha=\frac{\alpha}{\alpha-1}(T_\alpha-1)\) and \(j_\alpha(x)=\frac{S_\alpha(x)-1}{\alpha-1}\) have removable singularities along \(\alpha=1\) and are holomorphic on \(\Omega\). The same proof applies when a small signed central mass \(r\) is added, and when a central pair is parameterized by its squared radius \(r\): its average likelihood factor \(e^{-\alpha r/2}\cosh(\alpha\sqrt r\,y)\) is entire in \((\alpha,r)\) with growth \(O(e^{C\sqrt{|r|}|y|})\), so keeping \(|r|\) small preserves endpoint dominance on both tails.
\end{proof}

By Lemma~\ref{lem:analyticity} and the holomorphic implicit function theorem, the old stationary branch continues analytically in \((A,\alpha)\) near every maximizer, with common occupied height \(c=c(A,\alpha)\).

An index \((z,l)\) denotes evaluation of the \(l\)th derivative in the corresponding kernel variable at \(z\); a list of such indices denotes the associated matrix of evaluations.

\subsection{Response homotopy and upward crossing}

\begin{proposition}[Strict upward crossing at every order]\label{prop:crossing}
Fix \(\alpha\in(0,\infty)\), and let \(\pi\) be a critical maximizer at amplitude \(A\) (so \(E_\alpha(\pi)=0\)). Along the analytic continuation of the old \(n\)-point stationary branch in \(A\) at fixed \(\alpha\),
\begin{equation}\label{eq:upward}
 \partial_A E_\alpha>0.
\end{equation}
\end{proposition}
\begin{proof}
Write \(j=j_\alpha\), \(S=S_\alpha\), \(K=K_\alpha\), \(c=j(A)\), \(D=j'(A)>0\), and \(p_E=\pi\{A\}=\pi\{-A\}>0\). Put \(k=0\) for a birth (\(n\) even) and \(k=2\) for a split (\(n\) odd). Let \(\mathcal S\) be the sorted index list containing the value slot \((x_i,0)\) at every occupied atom \(x_1<\cdots<x_n\) and the first-derivative slot \((x_i,1)\) at every occupied interior atom \(-A<x_i<A\). Set \(G:=K(\mathcal S,\mathcal S)\) (positive definite by linear independence of the Gaussian likelihood and derivative features, as in~\eqref{eq:hessian}) and let \(\Lambda\succeq0\) be the diagonal matrix with entries \(-j''(x_i)/p_i\ge0\) on the interior first-derivative slots and \(0\) elsewhere. Write \(D_L=(-A,1)\), \(D_R=(A,1)\), and let \(e_L,e_R\) be the coordinate vectors of the endpoint value slots in \(\mathcal S\).

For \(s\in[0,1]\), since \(G+s\Lambda\succ0\), define \(b(s)\) and \(U_s(x)\) uniquely by
\begin{align}
 (G+s\Lambda)b(s)&=sD(e_L+e_R)-p_E\bigl[K(\mathcal S,D_R)-K(\mathcal S,D_L)\bigr],\nonumber\\
 U_s(x)&=K(x,\mathcal S)b(s)+p_E\bigl[K(x,D_R)-K(x,D_L)\bigr].\label{eq:homotopy}
\end{align}
Write the value-slot entries of \(b(s)\) as \(b_{i,0}\), write the interior first-derivative entries as \(p_i u_i\), and set \(u_1=-1\), \(u_n=1\). By uniqueness and reflection symmetry, \(U_s\) is even and \(u_{n+1-i}=-u_i\). Equation~\eqref{eq:homotopy} reads
\[
 U_s(\pm A)=sD,\qquad U_s(x_i)=0,\qquad
 U_s'(x_i)=s j''(x_i)u_i\quad(-A<x_i<A).
\]

We verify that at \(s=1\) this system recovers the amplitude derivative along the old branch. Denoting \(\partial_A\) along the old branch by dots, set \(H(x):=-\dot j(x)=\sum_i\dot p_i K(x,x_i)+\sum_i p_i\dot x_i\partial_z K(x,x_i)\) (with \(\dot x_n=1,\ \dot x_1=-1\)), and put
\[
 \widetilde U(x):=H(x)+\frac{\dot c}{S(A)}S(x).
\]
By the first identity in~\eqref{eq:two-identities}, \(\frac{\dot c}{S(A)}S(x)=\frac{\alpha\dot c}{S(A)}\sum_i p_i K(x,x_i)\) lies in the span of the occupied value columns of \(K\). Differentiating \(j(x_i)-c=0\) and \(j'(x_i)=0\) along the old branch yields \(H(x_i)+\dot c=0\) and \(H'(x_i)=j''(x_i)\dot x_i\) at interior atoms, and \(H(\pm A)+\dot c=D\) at the endpoints. Because \(S(x_i)=S(A)\) at all occupied atoms and \(S'(x_i)=(\alpha-1)j'(x_i)=0\) at all interior atoms, \(\widetilde U\) satisfies all interpolation conditions of~\eqref{eq:homotopy} at \(s=1\); hence \(U_1=\widetilde U\). At the origin, \(S(0)=S(A)\) in the birth case (\(k=0\)), while \(S''(0)=(\alpha-1)j''(0)=0\) in the split case (\(k=2\)). Therefore
\[
 -U_1^{(k)}(0)=\begin{cases}
 \dot j(0)-\dot c=\partial_A E_\alpha,&k=0,\\
 \dot j''(0)=\partial_A E_\alpha,&k=2.
 \end{cases}
\]

We claim that \(U_s^{(k)}(0)\ne0\) for all \(s\in[0,1]\). Suppose otherwise at some \(s\), put \(M=\max_i|u_i|\ge1\), and consider \(F_v=U_s+vj'\). By~\eqref{eq:row-kernel} and~\eqref{eq:two-identities}, \(e^{\alpha x^2/2}F_v(x)\) is the bilateral Laplace transform against \(\alpha^{-1}m_\alpha^{1/\alpha-2}d\gamma\) of
\[
 \sum_{i=1}^n\bigl[b_{i,0}+\alpha p_i(u_i+v)(y-x_i)\bigr]e^{\alpha(x_i y-x_i^2/2)}.
\]
Set \(v=M\) directly. Some \(u_i=-M\) by antisymmetry, so one linear coefficient vanishes and the exponential-polynomial dimension drops to at most \(2n-1\). The zero-budget argument of Lemma~\ref{lem:zero-budget} therefore bounds the real zero multiplicity of \(F_M\) by \(2n-2\). This function is nonzero since \(F_M(A)=(s+M)D>0\).

To obtain the contradictory lower bound, at each interior zero of \(F_M\) denote its multiplicity by \(m\) and its crossing sign by \(\sigma\), equal to \(1\) for an upward crossing, \(-1\) for a downward crossing and \(0\) for an even-order zero. Every zero contributes \(m-\sigma\ge0\), and a zero with \(F_M'\le0\) contributes at least \(2\): a simple zero must cross downward, and an upward crossing with zero derivative has order at least three. At every ordinary occupied interior node, \(F_M=0\) and \(F_M'=j''(x_i)(su_i+M)\le0\). At a birth the assumed central vanishing adds a simple downward zero, since \(F_M'(0)=M j''(0)<0\). At a split the center has a downward zero of order three, since \(U_s(0)=U_s''(0)=0\), \(U_s\) is even and \(j^{(4)}(0)<0\). Thus the sum of \(m-\sigma\) over interior zeros is at least \(2n-2\) in either case (the cubic zero contributes \(4\)).

Since \(F_M(-A)=(s-M)D\le0\) and \(F_M(A)>0\), the sum of interior crossing signs is \(1\) if \(F_M\) is negative immediately to the right of \(-A\), and \(0\) otherwise. In the latter case \(F_M(-A)=0\), supplying at least one further zero at the endpoint. Hence the total multiplicity on \([-A,A]\) is at least \(2n-1\), contradicting the upper bound.

It remains to determine the sign at \(s=0\), which needs no determinant formula. The interpolation conditions give zeros at both endpoints and double zeros at all interior atoms, for a total multiplicity of at least \(2n-2\). The source formula above with \(s=v=0\) bounds the total real zero multiplicity of \(U_0\) by \(2n-1\), using the same exponential-polynomial and variation-diminishing argument as in Lemma~\ref{lem:zero-budget}. Since \(U_0\) is even, its total real zero multiplicity is even, hence at most \(2n-2\). The transform is not identically zero and is positive for sufficiently large positive \(x\): the source exponential polynomial has leading term as \(y\to+\infty\) given by \(\bigl[b_{n,0}+\alpha p_E(y-A)\bigr]e^{\alpha(Ay-A^2/2)}\), which is eventually positive and dominates the lower exponents. More explicitly, if the source is positive on \(y>R\), its Laplace integral over \([R+1,R+2]\) dominates the absolute integral over \(y\le R\) as \(x\to+\infty\), since the fixed positive integration measure has Gaussian tails. Multiplication by \(e^{-\alpha x^2/2}\) does not affect the sign.

Thus the prescribed zeros exhaust the budget, so the right endpoint is a simple zero and every interior zero is exactly double. Positivity to the right of \(A\) implies \(U_0<0\) throughout \((-A,A)\) off the prescribed zeros. In the birth case this gives \(U_0(0)<0\); in the split case the exact double zero and negative sign give \(U_0''(0)<0\). Continuity and nonvanishing along the homotopy give \(U_1^{(k)}(0)<0\), proving~\eqref{eq:upward}.
\end{proof}

\section{Local unfolding, curvature jumps, and global threshold curves}\label{sec:global}

\subsection{Local unfolding and capacity curvature jump}

Fix a critical maximizer at \((A_0,\alpha_0)\) with \(n\) atoms. Let \(z\) be the old independent even coordinates from Section~\ref{sec:crossing}, and introduce one scalar transition coordinate \(r\ge0\):
\begin{itemize}
\item \emph{Birth (\(n\) even)}: \(r\) is the new central atom mass, transferred equally from the two endpoints (each endpoint mass becomes \(p_E-r/2\));
\item \emph{Split (\(n\) odd)}: the central mass \(p_0\) is split equally onto \(\{-\sqrt r,\sqrt r\}\).
\end{itemize}
Both constructions represent physical laws in \(\mathcal P(I_A)\) for small \(r\ge0\). Write \(V(A,\alpha,z,r)\) for the objective \(V_\alpha\) in these coordinates, which is jointly real analytic near \((A_0,\alpha_0,z_0,0)\) by Lemma~\ref{lem:analyticity}.

\begin{lemma}[Local unfolding and curvature jump]\label{lem:unfolding}
Near \((A_0,\alpha_0)\), eliminating \(z\) via \(\nabla_z V=0\) yields a real-analytic reduced objective \(B(A,\alpha,r)\) satisfying \(d(A,\alpha):=-B_{rr}(A,\alpha,0)>0\) near the base point; abbreviate \(d=d(A_0,\alpha_0)\). Set \(g(A,\alpha):=B_r(A,\alpha,0)\). Then \(g(A_0,\alpha_0)=0\) and \(\partial_A g(A_0,\alpha_0)>0\). In a neighborhood of \((A_0,\alpha_0)\):
\begin{enumerate}
\item For \(g(A,\alpha)\le0\), the old \(n\)-point branch attains capacity.
\item For \(g(A,\alpha)>0\), the equation \(B_r(A,\alpha,r_*)=0\) has a unique small positive solution
\[
 r_*(A,\alpha)=\frac{g(A,\alpha)}{d(A,\alpha)}+O(g^2).
\]
The resulting \((n+1)\)-point law attains capacity.
\item There exists a strictly positive real-analytic function \(J(A,\alpha)\) such that
\begin{equation}\label{eq:cap-jump}
 C_\alpha(A)=C_{\mathrm{old}}(A,\alpha)+J(A,\alpha)\max\{g(A,\alpha),0\}^2,
 \qquad J(A_0,\alpha_0)=\frac{1}{2T_{\alpha_0}d},
\end{equation}
where \(C_{\mathrm{old}}\) is the Sibson value of the old \(n\)-point branch and \(T_{\alpha_0}=T_{\alpha_0}(\pi_{A_0,\alpha_0})\). In particular, at fixed \(\alpha_0\), \(\partial_A C_{\alpha_0}\) is continuous across \(A_0\) and \(\partial_A^2 C_{\alpha_0}(A_0+)-\partial_A^2 C_{\alpha_0}(A_0-)=(\partial_A g)^2/(T_{\alpha_0}d)>0\).
\end{enumerate}
\end{lemma}
\begin{proof}
At \((A_0,\alpha_0,z_0,0)\), the joint negative Hessian \(-D_{(z,r)}^2 V\) is strictly positive definite. Indeed, in the birth case the variation \(\partial_r m_\alpha\) adds the function \(\ell_0^\alpha-\frac12(\ell_A^\alpha+\ell_{-A}^\alpha)\), which is linearly independent of the old variation columns; in the split case \(\partial_r m_\alpha\) adds \(\frac{p_0}{2}\partial_x^2(\ell_x^\alpha)|_{x=0}\), again linearly independent of the old columns by confluent exponential-polynomial independence. In the split case, the second derivative of the coordinate map \(\pm\sqrt r\) contributes an additional curvature term \(p_0 j_\alpha^{(4)}(0)/12<0\) to \(V_{rr}\) (since the symmetric average of an even smooth function at \(\pm\sqrt r\) expands as \(j(0)+\frac12 r j''(0)+\frac{1}{24}r^2 j^{(4)}(0)+O(r^3)\)), while the mixed term with \(\dot p_0\) vanishes because \(j_\alpha''(0)=0\). Thus \(-D_{(z,r)}^2 V\succ0\), and Schur complementation yields \(d=-B_{rr}(A_0,\alpha_0,0)>0\).

By the envelope relation, \(g(A,\alpha)=E_\alpha\) at a birth and \(g(A,\alpha)=\frac12 p_0 E_\alpha\) at a split, so \(g(A_0,\alpha_0)=0\) and \(\partial_A g(A_0,\alpha_0)>0\) by Proposition~\ref{prop:crossing}. On \(g\le0\), Lemma~\ref{lem:center-test} certifies the old \(n\)-point branch. On \(g>0\), solving \(B_r(A,\alpha,r_*)=0\) by the analytic implicit function theorem gives \(r_*=g/d(A,\alpha)+O(g^2)>0\), producing a physical \((n+1)\)-point stationary law with positive masses and distinct nodes. After a birth, the occupied center retains \(j_\alpha''(0)<0\) by continuity; after a split, the function \(v\mapsto j_\alpha(\sqrt v)\) has strictly negative second derivative near \(v=0\) (its value at criticality is \(j_\alpha^{(4)}(0)/12<0\)), so stationarity at \(v=r_*>0\) forces \(j_\alpha(\sqrt{r_*})>j_\alpha(0)\). In both cases the center test of Lemma~\ref{lem:center-test} is strictly negative, certifying global optimality of the \((n+1)\)-point law.

Finally, since \(B_r(A,\alpha,r_*)=0\), Taylor integration gives
\[
 B(A,\alpha,r_*)-B(A,\alpha,0)=-r_*^2\int_0^1 u\,B_{rr}(A,\alpha,u r_*)\,du.
\]
Since \(r_*=0\) on the analytic curve \(g=0\) and \(\partial_Ag>0\) there, \(g\) is a local coordinate and \(r_*/g\) extends analytically with value \(1/d(A,\alpha)\) on that curve. Hence \(V_{\mathrm{new}}-V_{\mathrm{old}}=\widetilde J(A,\alpha)g^2\) for a positive analytic \(\widetilde J\) with \(\widetilde J(A_0,\alpha_0)=(2d)^{-1}\). Passing from \(V_\alpha\) to \(I_\alpha\) (whose derivative with respect to \(V_\alpha\) is \(T_\alpha^{-1}>0\), continuously extending to \(1\) at \(\alpha=1\)) gives~\eqref{eq:cap-jump} and the stated second-derivative jump.
\end{proof}

\subsection{Proof of Theorem~\ref{thm:main}}

\begin{proof}[Proof of Theorem~\ref{thm:main}]
Existence, uniqueness, even symmetry, finite discreteness, and endpoint occupation are established in Lemma~\ref{lem:exist-unique} and Proposition~\ref{prop:discrete}.

\emph{Small-amplitude binary regime.} Fix \(\alpha\in(0,\infty)\). For the symmetric binary law \(\pi_0=\frac12(\delta_{-A}+\delta_A)\), as \(A\downarrow0\) we have \(m_\alpha(y)\to1\), so \(S_\alpha(x)\to\int e^{\alpha x y-\alpha x^2/2}\,d\gamma(y)=e^{\alpha(\alpha-1)x^2/2}\) and \(j_\alpha(x)\to(e^{\alpha(\alpha-1)x^2/2}-1)/(\alpha-1)\) (with limit \(x^2/2\) at \(\alpha=1\)) in \(C^\infty_{\mathrm{loc}}(\mathbb R)\) by Gaussian domination. Hence \(j_\alpha''(x)\to\alpha>0\) uniformly for \(x\in[-A,A]\) as \(A\downarrow0\). For all sufficiently small \(A>0\), \(j_\alpha\) is strictly convex on \([-A,A]\) and achieves its maximum solely at \(\pm A\), so \(N_\alpha(A)=2\).

\emph{Unboundedness of \(N_\alpha(A)\).} For any \(n\)-point input \(X\), the data-processing inequality for Sibson's \(\alpha\)-mutual information \cite{verdu} gives
\[
 I_\alpha(X;Y)\le I_\alpha(X;X)=\frac{\alpha}{\alpha-1}\log\sum_{i=1}^n p_i^{1/\alpha}\le\log n,
\]
where the expression preceding \(\log n\) is the R\'enyi entropy of order \(1/\alpha\), with the Shannon limit at \(\alpha=1\). Conversely, given any integer \(m_0\ge2\), let \(X_A\) be uniform on \(m_0\) equally spaced points in \([-A,A]\) with spacing \(2A/(m_0-1)\), and let \(\hat X(Y)\) be the nearest-neighbor decoder. As \(A\to\infty\), the transition matrix \(P_{\hat X\mid X_A}\) converges to the \(m_0\times m_0\) identity matrix; by data processing and continuity of \(I_\alpha\) on finite alphabets, \(\liminf_{A\to\infty}C_\alpha(A)\ge\lim_{A\to\infty}I_\alpha(X_A;\hat X(Y))=\log m_0\). Thus \(C_\alpha(A)\to\infty\) and hence \(N_\alpha(A)\to\infty\) as \(A\to\infty\).

\emph{Staircase and global analytic curves.} Fix \(\alpha\in(0,\infty)\). Every noncritical amplitude has a neighborhood on which the unique analytic stationary branch retains \(E_\alpha<0\) and constant support cardinality; every critical amplitude has a neighborhood governed by Lemma~\ref{lem:unfolding}, in which the support cardinality jumps from \(n\) (for \(A\le A_0\)) to \(n+1\) (for \(A>A_0\)). Hence critical amplitudes are isolated on \((0,\infty)\), finite on every compact subinterval, and every transition increases \(N_\alpha(A)\) by exactly one. Starting from \(N_\alpha(A)=2\) near \(A=0\) and tending to \(\infty\), \(N_\alpha(A)\) visits every integer \(n\ge2\) in order, with a unique threshold \(a_n(\alpha)\) separating \(N_\alpha=n\) from \(N_\alpha=n+1\).

Finally, at every \((a_n(\alpha_0),\alpha_0)\) with \(\alpha_0\in(0,\infty)\), the local wall equation \(g(A,\alpha)=0\) of Lemma~\ref{lem:unfolding} satisfies \(\partial_A g(a_n(\alpha_0),\alpha_0)>0\). By the real-analytic implicit function theorem, \(g(A,\alpha)=0\) defines a unique real-analytic curve \(A=\tilde a_n(\alpha)\) in a neighborhood of \(\alpha_0\), along which the critical law has \(n\) occupied atoms and separates \(N_\alpha=n\) from \(N_\alpha=n+1\). By uniqueness of the threshold \(a_n(\alpha)\) at each \(\alpha\), \(\tilde a_n(\alpha)=a_n(\alpha)\) locally, so these local real-analytic graphs glue into a globally defined real-analytic function \(a_n:(0,\infty)\to(0,\infty)\), along which the ordered locations and masses are real analytic in \(\alpha\). Together with Lemma~\ref{lem:unfolding}, this completes the proof of Theorem~\ref{thm:main}.
\end{proof}

\section{The \texorpdfstring{\(\alpha=1/2\)}{half-order} matrix reduction and cross-order continuation}\label{sec:half}

We now specialize to \(\alpha=1/2\) and establish Theorem~\ref{thm:half-continuation}.

\subsection{Integral-free Gaussian-kernel quadratic program at \(\alpha=1/2\)}

For \(\alpha=1/2\) and any finite-support law \(\pi=\sum_{i=1}^n p_i\delta_{x_i}\), expanding \(m_{1/2}(y)^2\) and evaluating the Gaussian integral explicitly gives
\begin{align*}
 T_{1/2}(\pi)&=\sum_{i,j=1}^n p_i p_j\int_{\mathbb R}
  e^{(x_i+x_j)y/2-(x_i^2+x_j^2)/4}\,d\gamma(y)\\
 &=\sum_{i,j=1}^n p_i p_j e^{-(x_i-x_j)^2/8}=p^\top R(x)\,p,
\end{align*}
where \(R(x)_{ij}=\exp(-(x_i-x_j)^2/8)\). Since the Gaussian kernel has strictly positive Fourier transform, \(R(x)\) is strictly positive definite for distinct nodes \(x_1<\cdots<x_n\). Moreover, \(I_{1/2}(\pi)=-\log(p^\top R(x)p)\), and the row function is \(j_{1/2}(t)=-2(W(x;t)-1)\), where
\[
 W(x;t):=S_{1/2}(t)=\sum_{i=1}^n p_i e^{-(t-x_i)^2/8}.
\]
The KKT conditions~\eqref{eq:kkt} become \(W(x;t)\ge T_{1/2}(\pi)\) on \([-A,A]\) with equality at each atom \(x_i\). In particular, \(R(x)p=T_{1/2}(\pi)\mathbf 1\) together with \(\mathbf 1^\top p=1\) yields the closed-form weights and capacity
\[
 p=\frac{R(x)^{-1}\mathbf 1}{\mathbf 1^\top R(x)^{-1}\mathbf 1},\qquad
 T_{1/2}(\pi)=\frac{1}{\mathbf 1^\top R(x)^{-1}\mathbf 1}.
\]
At the optimal locations, \(C_{1/2}(A)=\log(\mathbf 1^\top R(x)^{-1}\mathbf 1)\). Thus, for a symmetric \(n\)-point critical law at \(\alpha=1/2\), all probability weights are eliminated algebraically, leaving only \(m:=\lfloor n/2\rfloor\) scalar unknowns (the amplitude \(A\) and the \(m-1\) positive interior locations) governed by the elementary equations \(W'(x_i)=0\) and either \(W(0)=W(A)\) (\(n\) even) or \(W''(0)=0\) (\(n\) odd).

\begin{lemma}[Explicit first two thresholds at \(\alpha=1/2\)]\label{lem:half-first-two}
Let \(t:=e^{-A^2/8}\in(0,1)\).
\begin{enumerate}
\item For \(n=2\), the binary law \(\frac12(\delta_{-A}+\delta_A)\) reaches criticality at the unique root \(t_*\in(0,1)\) of \(t^3+t^2+t=1\) (\(t_*\approx0.543689\)), giving \(a_2(1/2)=2\sqrt{2\log(1/t_*)}\approx2.20795\).
\item For \(n=3\), the three-point law on \(\{-A,0,A\}\) reaches criticality at the unique root \(t_2\in(0,t_*)\) of \(2t(2\log(1/t)-1)-1+t+t^2+t^3=0\) (\(t_2\approx0.145304\)), giving \(a_3(1/2)=2\sqrt{2\log(1/t_2)}\approx3.92829\).
\end{enumerate}
\end{lemma}
\begin{proof}
For \(n=2\) with nodes \(\{-A,A\}\) and \(p_1=p_2=1/2\), we have \(W(A)=\frac12(1+e^{-A^2/2})=\frac12(1+t^4)\) and \(W(0)=e^{-A^2/8}=t\). Hence
\[
 W(0)-W(A)=t-\frac{1+t^4}{2}=\frac{1-t}{2}\bigl(t^3+t^2+t-1\bigr).
\]
Since \(t^3+t^2+t-1\) is strictly increasing on \((0,1)\) from \(-1\) to \(2\), it has a unique root \(t_*\in(0,1)\), corresponding to \(a_2(1/2)=2\sqrt{2\log(1/t_*)}\).

For \(n=3\) with nodes \(\{-A,0,A\}\) and weights \((p_E,p_0,p_E)\) (\(t\in(0,t_*)\)), the linear system \(R(x)p=T_{1/2}\mathbf 1\) gives
\[
 (1+t^4)p_E+t p_0=2t p_E+p_0\implies
 \frac{p_0}{p_E}=\frac{1-2t+t^4}{1-t}=1-t-t^2-t^3>0.
\]
Differentiating \(W(x;s)=p_0 e^{-s^2/8}+p_E\bigl(e^{-(s-A)^2/8}+e^{-(s+A)^2/8}\bigr)\) twice at \(s=0\) and using \(A^2=8\log(1/t)\) yields
\[
 \frac{4\,W''(0)}{p_E}
 =2t\bigl(2\log(1/t)-1\bigr)-\frac{p_0}{p_E}
 =2t\bigl(2\log(1/t)-1\bigr)-1+t+t^2+t^3=:h(t).
\]
The cubic defining \(t_*\) gives \(t_*<3/5\). Hence \(h''(t)=-4/t+2+6t<0\) on \((0,t_*]\), and \(h\) is strictly concave. Moreover \(h(0+)=-1\), and \(h(t_*)=2t_*(2\log(1/t_*)-1)>0\), since \(\log(5/3)>1/2\) by the inequality \(\log u>2(u-1)/(u+1)\) for \(u>1\). Thus \(h\) has a unique root \(t_2\in(0,t_*)\), corresponding to \(a_3(1/2)=2\sqrt{2\log(1/t_2)}\).
\end{proof}

\subsection{Proof of Theorem~\ref{thm:half-continuation}}

\begin{proof}[Proof of Theorem~\ref{thm:half-continuation}]
Part~(1) follows immediately from the derivation above and Lemma~\ref{lem:half-first-two}. For Part~(2), fix \(n\ge2\) and let \(F_n(z,A,\alpha)=0\) denote the system consisting of the old stationarity equations \(\nabla_z V_\alpha(z,A,\alpha)=0\) together with the single center criticality equation \(E_\alpha(z,A,\alpha)=0\) (from~\eqref{eq:center-test}), where \(z\) ranges over strictly ordered positive interior locations and strictly positive masses. By Lemma~\ref{lem:center-test} and Theorem~\ref{thm:main}, for every \(\alpha\in(0,\infty)\) this system has a unique admissible root \((z(\alpha),a_n(\alpha))\), which is real analytic in \(\alpha\).

At every \(\alpha\in(0,\infty)\), the block Jacobian
\[
 D_{(z,A)}F_n=\begin{pmatrix}D_z^2 V_\alpha & \partial_A\nabla_z V_\alpha\\
 \nabla_z E_\alpha^\top & \partial_A E_\alpha\end{pmatrix}
\]
has invertible upper-left block \(D_z^2 V_\alpha\prec0\) (by~\eqref{eq:hessian}), and its Schur complement with respect to \(D_z^2 V_\alpha\) is precisely the total derivative of \(E_\alpha\) with respect to \(A\) along the old stationary branch \(\nabla_z V_\alpha=0\), which is strictly positive by Proposition~\ref{prop:crossing}. Hence \(D_{(z,A)}F_n\) is invertible at every \(\alpha\in(0,\infty)\). Differentiating \(F_n(z(\alpha),a_n(\alpha),\alpha)=0\) in \(\alpha\) yields the stated globally nonsingular ODE on \((0,\infty)\).

Finally, for any fixed \(u\in(0,1)\), the curve \(A(\alpha)=(1-u)a_{n-1}(\alpha)+u a_n(\alpha)\) remains strictly inside the open \(n\)-point phase for all \(\alpha\in(0,\infty)\). Along this path, \(D_z^2 V_\alpha\prec0\) is invertible everywhere, so the optimal \(n\)-point coordinates \(z(\alpha)\) evolve analytically on \((0,\infty)\) via
\[
 \frac{dz}{d\alpha}=-(D_z^2 V_\alpha)^{-1}
 \left(\partial_A\nabla_z V_\alpha\,\frac{dA}{d\alpha}
 +\partial_\alpha\nabla_z V_\alpha\right).
\]
\end{proof}

\section{Interior flatness, half-line equilibrium, and all-order capacity asymptotics}\label{sec:seed-capacity}

Throughout Sections~\ref{sec:seed-capacity} and~\ref{sec:sibson-count}, fix \(\alpha>0\), allow generic positive constants \(c,C,R\) to depend on \(\alpha\), and use the rescaled coordinate \(x'=\sqrt\alpha\,x\in I=[-A',A']\), where \(A'=\sqrt\alpha A\). In the estimates for large amplitude we take \(A'\ge1\). Recall \(g_{A,\alpha}=\phi*\tilde\pi_{A,\alpha}\), \(\mu=\mu_{A,\alpha}=M_{A,\alpha}\tilde\pi_{A,\alpha}\), \(\nu=\mu-dx'\), \(F=H\mu=1+\delta\), and \(U_\alpha=H(\Phi_\alpha(F))\). Direct substitution in~\eqref{eq:sibson-def} gives
\begin{equation}\label{eq:C-from-M}
\begin{gathered}
 \int_{\mathbb R} F(y)\,dy=\int_{\mathbb R} F(y)^{1/\alpha}\,dy=M_{A,\alpha},\\
 C_\alpha(A)=\log M_{A,\alpha}-\frac12\log(2\pi)-\frac{\alpha\log\alpha}{2(\alpha-1)},
\end{gathered}
\end{equation}
with the continuous limit \(-\frac12\) for \(-\frac{\alpha}{2(\alpha-1)}\log\alpha\) at \(\alpha=1\). The change of variables in the same Gaussian integral gives, for \(\alpha\ne1\),
\[
 \frac{S_\alpha(x)}{T_\alpha}
 =\frac{H(g_{A,\alpha}^{\,1/\alpha-1})(\sqrt\alpha\,x)}
        {\int_{\mathbb R} g_{A,\alpha}^{\,1/\alpha}}
 =H(F^{1/\alpha-1})(\sqrt\alpha\,x).
\]
Here \(M_{A,\alpha}^{1/\alpha-1}=(\int_{\mathbb R} g_{A,\alpha}^{1/\alpha})^{-1}\). With \(c=(T_\alpha-1)/(\alpha-1)\) from~\eqref{eq:kkt}, this yields
\begin{equation}\label{eq:scaled-row}
 U_\alpha(x')=\frac{\alpha}{T_\alpha}
           \bigl(c-j_\alpha(x'/\sqrt\alpha)\bigr).
\end{equation}
The identity at \(\alpha=1\) follows directly from \(M_{A,1}=e^{h(g_{A,1})}\). Consequently the optimality conditions~\eqref{eq:kkt} become
\begin{equation}\label{eq:scaled-kkt}
 U_\alpha(x')\ge0\quad(x'\in I),\qquad
 U_\alpha(x')=0\quad(x'\in\operatorname{supp}\mu),
\end{equation}
with \(U_\alpha'(x')=0\) at every interior atom. Note that \(\Phi_\alpha(1)=0\), \(\Phi_\alpha'(v)=v^{1/\alpha-2}>0\) for all \(v>0\), and \(\Phi_\alpha(1+\delta)=\delta+O(\delta^2)\) near \(\delta=0\).

\subsection{Interior flatness for all \(\alpha>0\)}

\begin{lemma}[All-order interior flatness]\label{lem:sibson-seed}
For each \(\alpha\in(0,\infty)\), there exist constants \(c_\alpha,C,R_\alpha>0\) such that for all \(A'\ge1\), writing \(d_I(y):=\operatorname{dist}(y,I)\):
\begin{enumerate}
\item \(\mu([t,t+1])\le C\) for all \(t\in\mathbb R\);
\item On \(\mathbb R\),
\[
 c_\alpha e^{-(d_I(y)+2R_\alpha)^2/2}\le F(y)\le C e^{-d_I(y)^2/2}.
\]
In particular, \(F\) is bounded away from zero on \(I\). Moreover,
\[
 |\Phi_\alpha(F(y))|\le\begin{cases}
 C,&0<\alpha<1,\\
 C(1+d_I(y)^2),&\alpha=1,\\
 C e^{\frac{\alpha-1}{2\alpha}d_I(y)^2+C d_I(y)},&\alpha>1;
 \end{cases}
\]
\item for every \(z\in I\) with depth \(s=A'-|z|\),
\begin{equation}\label{eq:sibson-seed}
 |\delta(z)|\le C e^{-c_\alpha s^{2/3}},
\end{equation}
every pair of consecutive atoms with midpoint of depth \(s\) has rescaled spacing at most \(C(1+s)^{-1/3}\), and \(M_{A,\alpha}=2A'+O_\alpha(1)\).
\end{enumerate}
\end{lemma}
\begin{proof}
\emph{Noise-scale bounds.} If a unit interval carries \(\mu\)-mass \(m>0\) containing an atom \(t\), then \(F(y)\ge m(2\pi)^{-1/2}e^{-(|y-t|+1)^2/2}\). By monotonicity of \(\Phi_\alpha\) and the contact condition \(U_\alpha(t)=0\),
\[
 0\ge\int_{\mathbb R}\phi(u)\,
 \Phi_\alpha\!\left(m(2\pi)^{-1/2}e^{-(|u|+1)^2/2}\right)\,du.
\]
For \(m\ge1\) the integrand increases with \(m\), and its value at \(m=1\) is integrable against the Gaussian (for \(\alpha>1\), the quadratic growth coefficient of the negative potential is \((1-1/\alpha)/2<1/2\)). Monotone convergence, after subtraction of this integrable lower function, gives the limit \(\alpha/(\alpha-1)>0\) for \(\alpha>1\) and \(+\infty\) for \(\alpha\le1\). Thus \(m\le C\). Summing Gaussian tails over unit intervals then gives \(F(y)\le C e^{-d_I(y)^2/2}\) (using \((y-x)^2\ge d_I(y)^2+(x_0-x)^2\) for \(y\notin I\), where \(x_0\) is the closest endpoint of \(I\)) and \(\|F'\|_\infty\le C\). For the lower bound, monotonicity, \(\Phi_\alpha(1/2)<0\), and the uniform upper bound on \(F\) give an affine majorant \(\Phi_\alpha(v)\le C'v-c_\alpha'\) on \(0<v\le\sup F\), with \(c_\alpha'>0\): use the negative bound on \(v\le1/2\) and choose the slope sufficiently large on \(v\ge1/2\). Thus \(0\le U_\alpha(t)\le C'HF(t)-c_\alpha'\) on \(I\), giving a uniform positive lower bound for \(HF(t)\) at every order. Cutting off the Gaussian tail of \(HF=\phi_{\sqrt2}*\mu\) yields \(\mu([t-R_\alpha,t+R_\alpha])\ge c_\alpha\) on \(I\), which gives \(F(y)\ge c_\alpha' e^{-(d_I(y)+2R_\alpha)^2/2}\) on \(\mathbb R\) and hence the stated bounds on \(|\Phi_\alpha(F(y))|\).

\emph{Weighted estimate with a bounded potential.} Instead of truncating the signed input measure, truncate the potential:
\[
 \ell_I=\mathbf1_I\Phi_\alpha(F),\qquad U_I=H\ell_I .
\]
Both \(U_I\) and its first derivative are uniformly bounded on the line. The exterior growth bound from above gives, for \(x\in I\),
\begin{equation}\label{eq:sibson-potential-cutoff}
 |U_\alpha(x)-U_I(x)|+|U_\alpha'(x)-U_I'(x)|
 \le C e^{-c_\alpha\operatorname{dist}(x,\partial I)^2}.
\end{equation}
Indeed, if \(y\notin I\) and \(e\) is its closest endpoint, then \((y-x)^2\ge d_I(y)^2+|x-e|^2\); the quadratic growth coefficient of the exterior potential is strictly below \(1/2\). The Gaussian integrals are therefore uniformly bounded after removing the factor \(e^{-c_\alpha|x-e|^2}\), also for the first derivative (absorbing its polynomial factor by slightly reducing the Gaussian decay rates).

Fix \(z\in I\) at large depth \(s=A'-|z|\), put \(W=s^{2/3}\), and let \(w(y)=e^{-(y-z)^2/(2W^2)}\). By absolute Fubini with the bounded source \(\ell_I\) and the weighted signed measure \(w\nu\),
\begin{align*}
 \int_{\mathbb R}\ell_I H(w\nu)\,dy
 &=\int_{\mathbb R}w U_I\,d\nu\\
 &=-\int_I w U_\alpha\,dx+O_\alpha(e^{-c_\alpha s^{2/3}})
 \le C e^{-c_\alpha s^{2/3}} .
\end{align*}
Here the contact conditions give the second line on replacing \(U_I\) by \(U_\alpha\) on \(I\). To bound that replacement, split \(I\) at \(\operatorname{dist}(x,\partial I)=s/2\): in the boundary region \(|x-z|\ge s/2\), so \(w\le e^{-s^2/(8W^2)}\); in the other region the cutoff error itself supplies \(e^{-c_\alpha s^2}\) after retaining half its Gaussian decay. The remaining endpoint Gaussian integrals against \(|\nu|\) are uniformly bounded by the unit-interval mass bound. Off \(I\), \(\nu=-dx\) and the boundedness of \(U_I\) gives the same estimate by the Gaussian tail of \(w\).

Put \(B_W=\|w^{1/2}\delta\|_{L^2(\mathbb R)}\). On \(I\), the positive lower and upper bounds for \(F\) give \(\delta\ell_I\ge c_\alpha\delta^2\) and \(|\ell_I|\le C|\delta|\); off \(I\), \(\ell_I=0\) and \(\int_{I^c}w\delta^2\le C e^{-c_\alpha s^{2/3}}\) by the same Gaussian tail estimate. Apply the purely linear Gaussian-weight commutator bound of \cite[Lemma~3.1]{fan-etal}, which requires only the unit-interval variation bound on \(\nu\):
\[
 \|w^{-1/2}H(w\nu)-w^{1/2}\delta\|_2
 \le\theta B_W+C_\theta e^{-c_\theta W}.
\]
The preceding contact inequality and Cauchy--Schwarz now give
\[
 c_\alpha B_W^2\le C e^{-c_\alpha s^{2/3}}
       +C B_W(\theta B_W+C_\theta e^{-c_\theta W}).
\]
Fix \(\theta>0\) sufficiently small and absorb the quadratic term, then use Young's inequality to obtain \(B_W\le C e^{-c_\alpha s^{2/3}}\), with adjusted constants. Uniform Lipschitz continuity of \(\delta\) gives~\eqref{eq:sibson-seed}, the bandlimited test of \cite[Lemma~3.1]{fan-etal} yields the gap bound \(C(1+s)^{-1/3}\), and integrating \(F\) over \(\mathbb R\) gives \(M_{A,\alpha}=2A'+O_\alpha(1)\). Bounded depths are covered by the noise-scale bounds.
\end{proof}

\subsection{Half-line equilibrium and proof of Theorem~\ref{thm:sibson-capacity}}

\begin{lemma}[All-order envelope identity]\label{cap:sibson-envelope}
For every \(\alpha\in(0,\infty)\) and \(A>0\),
\begin{equation}\label{eq:sibson-envelope}
 \partial_{A'} M_{A,\alpha}=\frac{2}{\alpha}\,\tilde\mu_{A,\alpha}(\{0\})\,U_{A,\alpha}'(0).
\end{equation}
\end{lemma}
\begin{proof}
Use the fixed compact space \(\mathcal P([-1,1])\), writing \(\pi=(x\mapsto Ax)_\#\rho\) and \(J(A,\rho)=V_\alpha(\pi)\). The Gaussian bounds of Section~\ref{sec:variational}, also after differentiation in \(A\), show that \(J\) and \(\partial_A J\) are jointly continuous for \(A>0\) and weak convergence of \(\rho\). The unique maximizing \(\rho_A\) is continuous in \(A\): every subsequential limit maximizes the limiting objective by compactness and continuity. Comparing \(J(A+h,\rho_A)-J(A,\rho_A)\) and \(J(A+h,\rho_{A+h})-J(A,\rho_{A+h})\) with the difference of their optimal values, and letting \(h\to0\), gives the derivative of the optimal value as \(\partial_A J(A,\rho_A)\), including at thresholds.

Differentiation along this dilation gives
\[
 \partial_A J(A,\rho_A)=\int (x/A)j_\alpha'(x)\,d\pi_{A,\alpha}(x)
 =2\pi_{A,\alpha}\{A\}j_\alpha'(A),
\]
where the first equality follows by differentiating the likelihood factors in the objective, and the second uses the interior derivative contacts and symmetry. Since \(dI_\alpha/dV_\alpha=T_\alpha^{-1}\), \(U_{A,\alpha}'(0)=\sqrt\alpha\,T_\alpha^{-1}j_\alpha'(A)\) by~\eqref{eq:scaled-row}, and \(\partial_{A'}C_\alpha=\partial_{A'}M_{A,\alpha}/M_{A,\alpha}\) by~\eqref{eq:C-from-M}, the claimed identity follows. This argument does not require the support staircase or its analytic continuation.
\end{proof}

\begin{lemma}[Half-line equilibrium and strict convex minimization]\label{cap:sibson-unique}
Suppose \(\mu_*\) is a positive Radon measure supported on \([0,\infty)\) with uniformly bounded mass on unit intervals, \(F_*=H\mu_*\), \(F_*-1\in L^1([0,\infty))\), and \(U_*=H(\Phi_\alpha(F_*))\ge0\) on \([0,\infty)\) with \(U_*=0\) on \(\operatorname{supp}\mu_*\). Then \(\mu_*\) is the unique minimizer of \(\mathcal B_\alpha\) in Theorem~\ref{thm:sibson-capacity}. In particular there is at most one such equilibrium.
\end{lemma}
\begin{proof}
The unit-interval bound gives uniform boundedness and Lipschitz continuity of \(F_*\), so integrability of \(F_*-1\) implies \(F_*(y)\to1\) as \(y\to+\infty\). Hence \(F_*\) is bounded away from zero on \([0,\infty)\), and \(\Phi_\alpha(F_*)\in L^1([0,\infty))\). The Gaussian upper bound on the negative half-line and the lower bound \(F_*(y)\ge c e^{-(R-y)^2/2}\) there (using any fixed bounded interval of positive \(\mu_*\)-mass) give
\[
 |\Phi_\alpha(F_*(y))|
 \le C e^{\beta_+ y^2/2+C|y|},\qquad
 \beta_+=\max(0,1-1/\alpha)<1,\quad y<0.
\]
For \(\alpha=1\) this uses the polynomial bound on \(\log F_*\). Also \(\mathcal B_\alpha(\mu_*)\) is finite: \(P_\alpha(F_*)=O((F_*-1)^2)\) on the positive half-line, and \(\widetilde P_\alpha(F_*)\) is integrable on the negative half-line by Gaussian decay.

For any admissible competitor \(\mu\), let \(F=H\mu\). Its unit-interval bound gives \(F\le C_\mu\) everywhere and \(F(y)\le C_\mu e^{-y^2/2}\) for \(y<0\), so \((F+F_*)|\Phi_\alpha(F_*)|\) is integrable on the whole line. The strictly convex integrands of \(\mathcal B_\alpha\) differ by a constant and both have derivative \(\Phi_\alpha\). Their pointwise Bregman identity and absolute Fubini therefore give
\begin{align*}
 \mathcal B_\alpha(\mu)-\mathcal B_\alpha(\mu_*)
 &=\int_{[0,\infty)}U_*\,d\mu\\
 &\quad+\int_{\mathbb R}\bigl[
 P_\alpha(F)-P_\alpha(F_*)-\Phi_\alpha(F_*)(F-F_*)\bigr]\,dy\ge0,
\end{align*}
where the equilibrium contribution \(\int U_*\,d\mu_*\) vanishes by complementarity. All terms are well-defined: on the negative half-line the constant in \(P_\alpha\) cancels, and \(\widetilde P_\alpha(v)=O(v+v^{1/\alpha})\) near zero for \(\alpha\ne1\), or \(O(v(1+|\log v|))\) for \(\alpha=1\). Equality requires \(F=F_*\) by strict convexity, hence \(\mu=\mu_*\) by injectivity of Gaussian convolution on tempered measures.
\end{proof}

\begin{proof}[Proof of Theorem~\ref{thm:sibson-capacity}]
\emph{Half-line equilibrium and sum rule.} The uniform unit-interval bound gives vague precompactness of \(\{\tilde\mu_{A,\alpha}\}\). Along any vaguely convergent subsequence, Gaussian convolution gives local \(C^\infty\) convergence of \(F_{A,\alpha}\) to the convolution of the limiting measure. The uniform lower bound on \(F_{A,\alpha}\) on compact sets and the exterior growth estimates of Lemma~\ref{lem:sibson-seed} also give local \(C^\infty\) convergence of \(U_{A,\alpha}\): for fixed \(s\) the integrand is bounded by \(C e^{-\min(1,1/\alpha)y^2/2+C_s|y|}\), with polynomial factors for derivatives. The limiting \(U\) is nonnegative on \([0,\infty)\); for each continuous nonnegative compactly supported test function \(f\) on \([0,\infty)\), local uniform convergence and the mass bound give \(\int fU\,d\mu=\lim\int fU_{A,\alpha}\,d\tilde\mu_{A,\alpha}=0\). Thus the limit satisfies complementarity and inherits the integrable interior flatness estimate. Lemma~\ref{cap:sibson-unique} then identifies every subsequential limit with \(\mu_{\infty,\alpha}\).

The growth estimates make \(U_{\infty,\alpha}(z)=\int\phi(y-z)\Phi_\alpha(F_{\infty,\alpha}(y))\,dy\) entire. The positive part of \(\Phi_\alpha(F_{\infty,\alpha})\) is uniformly bounded, whereas for sufficiently negative \(y\) its value is bounded above by a strictly negative constant. Hence \(U_{\infty,\alpha}(s)<0\) for large negative \(s\), so it is not identically zero. Its real zeros have no finite accumulation point, and complementarity confines the support to these zeros. The support is infinite since \(F_{\infty,\alpha}(y)\to1\) as \(y\to+\infty\). The boundary sum rule follows directly from translation of the Gaussian convolution. Write \(F_*=F_{\infty,\alpha}\), \(U_*=U_{\infty,\alpha}\), and \(\mu_*=\mu_{\infty,\alpha}\). Since \(U_*\ge0\) on the half-line and vanishes at all occupied points, \(U_*'\) vanishes at every positive occupied point. Thus
\[
 \mu_*\{0\}U_*'(0)=\int_{[0,\infty)}U_*'\,d\mu_*
 =-\int_{\mathbb R}\Phi_\alpha(F_*)F_*'\,dy
 =\widetilde P_\alpha(0)-\widetilde P_\alpha(1)=\alpha .
\]
The second equality is absolute Fubini: on the positive half-line \(\Phi_\alpha(F_*)\) is integrable and the convolution of \(\mu_*\) with \(|\phi'|\) is bounded; on the negative half-line that convolution is bounded by \(C(1+|y|)e^{-y^2/2}\) by the unit-interval mass estimate, which absorbs the exterior potential growth. The last equality uses \(\widetilde P_\alpha'=\Phi_\alpha\) and \(F_*(-\infty)=0,\ F_*(+\infty)=1\). Since \(U_*'(0)\ge0\) by the contact condition whenever zero is occupied, the identity implies both \(\mu_*\{0\}>0\) and \(U_*'(0)>0\).

\emph{Capacity asymptotics.} By symmetry and~\eqref{eq:C-from-M},
\[
 \tfrac12 M_{A,\alpha}-A'
 =\int_{-\infty}^0 F_{A,\alpha}(y)\,dy+
   \int_0^{A'}(F_{A,\alpha}(y)-1)\,dy .
\]
The Gaussian exterior bound and the seed bound \(C e^{-c_\alpha y^{2/3}}\) on \(0\le y\le A'\) give integrable majorants independent of \(A'\). Thus local convergence and dominated convergence show that
\[
 M_{A,\alpha}-2A'\longrightarrow 2\alpha_*(\alpha).
\]
Only qualitative convergence is needed to identify this constant.

For the derivative bound, work in the original symmetric rescaled coordinate on \(I=[-A',A']\). Split \(\mu=\mu_R+\mu_L\) into its right and left halves, assigning half the central mass to each, and put \(F_R=H\mu_R,\ F_L=H\mu_L\). The contact derivative conditions and the same Fubini identity as above give
\[
 \tilde\mu_{A,\alpha}(\{0\})U_{A,\alpha}'(0)
 =-\int U_\alpha'\,d\mu_R
 =\int_{\mathbb R}\Phi_\alpha(F)F_R'\,dy .
\]
Here the sign changes because the right endpoint is reflected in the boundary coordinate. Since \(F_R=F-F_L\),
\begin{align*}
 \int_{\mathbb R}\Phi_\alpha(F)F_R'\,dy
 &=\widetilde P_\alpha(0)-\widetilde P_\alpha(F(0))\\
 &\quad+\int_{-\infty}^0\Phi_\alpha(F)F_R'\,dy
       -\int_0^\infty\Phi_\alpha(F)F_L'\,dy.
\end{align*}
Both error integrals are \(O_\alpha(e^{-c_\alpha (A')^{2/3}})\). Indeed, on the opposite half-lines the unit-interval mass bound gives \(|F_R'(y)|\le C(1+|y|)e^{-y^2/2}\) for \(y\le0\) and the reflected estimate for \(F_L'\) when \(y\ge0\). For \(|y|\le A'/2\) the seed estimate bounds \(|\Phi_\alpha(F)|\) by \(C e^{-c_\alpha(A')^{2/3}}\). For \(|y|>A'/2\), the Gaussian factors absorb the exterior growth of the potential (its quadratic coefficient is strictly less than \(1/2\)), giving \(O_\alpha(e^{-c_\alpha(A')^2})\) after integration. Finally \(\widetilde P_\alpha(F(0))=-\alpha+O_\alpha((F(0)-1)^2)\), by \(\widetilde P_\alpha'(1)=0\), and the seed estimate again applies. Therefore the endpoint product itself satisfies
\[
 \tilde\mu_{A,\alpha}(\{0\})U_{A,\alpha}'(0)
 =\alpha+O_\alpha(e^{-c_\alpha(A')^{2/3}}).
\]
The envelope identity~\eqref{eq:sibson-envelope} gives \(\partial_{A'}M_{A,\alpha}=2+O_\alpha(e^{-c_\alpha(A')^{2/3}})\). Integrating this error from \(A'\) to infinity and using the already identified limit yields
\[
 M_{A,\alpha}-2(A'+\alpha_*(\alpha))
 =-\int_{A'}^\infty(\partial_r M_{r/\sqrt\alpha,\alpha}-2)\,dr
 =O_\alpha(e^{-c_\alpha'(A')^{2/3}}),
\]
where \(\partial_r\) denotes differentiation of \(M_{r/\sqrt\alpha,\alpha}\) in the rescaled amplitude \(r\) and the exponential constant is reduced to absorb the polynomial tail factor. Substitution in~\eqref{eq:C-from-M} and in \(\partial_A C_\alpha=\sqrt\alpha\,(\partial_{A'}M_{A,\alpha})/M_{A,\alpha}\) gives both stated capacity estimates.

Finally, for the variational characterization, note that \(\widetilde P_\alpha(v)=v\Phi_\alpha(v)-\alpha v^{1/\alpha}\) and \(P_\alpha(v)=v\Phi_\alpha(v)-\alpha(v^{1/\alpha}-1)\), with \(P_\alpha'(v)=\widetilde P_\alpha'(v)=\Phi_\alpha(v)\). By Fubini's theorem,
\[
 \int_{\mathbb R}F_{\infty,\alpha}\Phi_\alpha(F_{\infty,\alpha})\,dy
 =\int_{[0,\infty)}U_{\infty,\alpha}\,d\mu_{\infty,\alpha}=0 .
\]
Using \(F-F^{1/\alpha}=\frac{\alpha-1}{\alpha}F\Phi_\alpha(F)\), this implies \(\int_{\mathbb R}(F_{\infty,\alpha}-F_{\infty,\alpha}^{1/\alpha})\,dy=0\) and hence
\begin{align*}
 \mathcal B_\alpha(\mu_{\infty,\alpha})
 &=-\alpha\left(\int_{-\infty}^0 F_{\infty,\alpha}^{1/\alpha}\,dy
 +\int_0^\infty(F_{\infty,\alpha}^{1/\alpha}-1)\,dy\right)\\
 &=-\alpha\,\alpha_*(\alpha).
\end{align*}
Lemma~\ref{cap:sibson-unique} already proves the unique minimizing property. Testing the Lebesgue measure on \([0,\infty)\), which is admissible and differs from the purely atomic minimizer, yields the strict inequality for \(\alpha_*(\alpha)\).
\end{proof}

\section{High-amplitude counting law across Sibson orders}\label{sec:sibson-count}

We now prove Theorem~\ref{thm:sibson-count}. The Shannon case \(\alpha=1\) is established in \cite{fan-etal}. Fix \(\alpha\ne1\) throughout this section and keep the rescaled amplitude \(A'=\sqrt\alpha\,A\), \(I=[-A',A']\), \(k=(A')^{1/3}\), and \(\ell=\Phi_\alpha(F)\), with all constants allowed to depend on the fixed order \(\alpha\). Write
\[
 w(y)=\frac{\ell(y)}{F(y)-1}
     =\int_0^1[1+\tau(F(y)-1)]^{1/\alpha-2}\,d\tau ,
\]
extended continuously to \(w=1\) at \(F=1\). By Lemma~\ref{lem:sibson-seed}, \(\mu\) has uniformly bounded unit-interval mass, \(c\le F\le C\) on \(I\), \(F(y)\le C e^{-d_I(y)^2/2}\) outside \(I\), where \(d_I(y)=\operatorname{dist}(y,I)\), and \(|F(y)-1|\le Ce^{-c(A'-|y|)^{2/3}}\) on \(I\). The reflection variation-diminishing argument of \cite[Lemma~4.1]{fan-etal} applies directly to \(U_\alpha(c+r)-U_\alpha(c-r)\): the positive divided difference of the strictly increasing function \(\Phi_\alpha\) preserves sign changes, both Gaussian convolutions converge absolutely by the seed growth bounds, and the endpoint derivative has the required strict sign by~\eqref{eq:slope}. To justify the nonzero-source step also at \(\alpha>1\), fix \(0<c<A'\) and set \(q(r)=\Phi_\alpha(F(c+r))-\Phi_\alpha(F(c-r))\). The growth bound makes \(e^{-r^2/2}q(r)\,dr\) a finite signed measure with all real exponential moments. If the reflected potential difference \(Hq\) were identically zero, uniqueness of the bilateral Laplace transform would give \(q=0\). Strict monotonicity of \(\Phi_\alpha\) would force \(F\) to be symmetric about both \(c\) and \(0\), hence \(2c\)-periodic, contradicting its Gaussian decay and strict positivity. The reflected potential difference is therefore nonzero, as required by the zero-count argument. The direction of the gap ordering also follows as in that lemma: near the origin the seed gap bound tends to zero, whereas a fixed wall neighborhood contains only a bounded number of nodes by Jensen's formula. For the latter, \(U_\alpha(A'+b)\) is bounded strictly below zero for a sufficiently large fixed \(b\), by the seed exterior bound on \(F\), monotonicity of \(\Phi_\alpha\), and the uniform upper bound on its positive part. The complex Gaussian estimate and the seed bounds give a uniform bound on every fixed disk centered there. Thus the positive interior gaps increase toward the right wall for sufficiently large \(A'\), except possibly the last gap, and the interior masses increase in the same direction, with the exceptional end indices of \cite[Lemma~4.1]{fan-etal}.

\subsection{A rank-shift comparison for Gaussian quadrature determinants}

For an even nonnegative weight \(\omega\), put
\[
 p_t^+(x,y)=\phi_{\sqrt t}(y-x)+\phi_{\sqrt t}(y+x),\qquad
 K_{\omega,+}(x,z)=\int_0^\infty p_1^+(x,y)p_1^+(z,y)\omega(y)\,dy ,
\]
where \(\phi_{\sqrt t}\) is the centered Gaussian density of variance \(t\). For equal-length ordered lists \(b,c\) of nonnegative coordinates, set
\[
 D_\omega(b,c)=\det K_{\omega,+}(b_i,c_j),\qquad
 R_\omega(b,c)=\frac{D_\omega(b,c)}
                    {\sqrt{D_\omega(b,b)D_\omega(c,c)}} .
\]
A repeated positive coordinate represents successive value and derivative slots starting at order zero, while the coordinate zero may occur at most once in a list. The even Gaussian kernel is strictly totally positive in this convention: for strictly ordered positive observation coordinates, the minors of \(p_1^+\) are positive by the ordered reflecting Brownian kernel (or by the power series of \(\cosh(xy)\) and generalized Vandermonde determinants in \(x^2,y^2\), which also establishes strict positivity for confluent positive coordinates and one zero value slot). Continuous Cauchy--Binet transfers strict positivity to \(K_{\omega,+}\) whenever \(\omega>0\) on a nonempty interval; in particular, \(0<R_\omega\le1\) by Gram Cauchy--Schwarz.

Let \(0<L\le\infty\) and \(\omega_0=\mathbf1_{[0,L]}\) on the half-line (extended evenly). Two ordered lists \(b,b'\) of length \(m\) have \emph{rank shift at most \(h\)} if
\[
 b_i\le b'_{i+h},\qquad b'_i\le b_{i+h},
 \quad 1\le i\le m-h .
\]

\begin{lemma}[Rank-shift determinant comparison]\label{lem:sibson-rank}
Let \(f\) be bounded and \(C^1\) on \([0,L]\), with \(\mathcal V_f=\int_0^L|f'(u)|\,du<\infty\). Put \(\omega=e^f\omega_0\). If \(b,b'\) and \(c,c'\) each have rank shift at most \(h\), then
\begin{equation}\label{eq:sibson-rank-partition}
 \left|\log\frac{D_\omega(b,c)}{D_{\omega_0}(b,c)}
       -\log\frac{D_\omega(b',c')}{D_{\omega_0}(b',c')}\right|
 \le h\mathcal V_f .
\end{equation}
Consequently, if \(b,c\) have rank shift at most \(h\), then
\begin{equation}\label{eq:sibson-rank-ratio}
 R_\omega(b,c)\ge e^{-h\mathcal V_f}R_{\omega_0}(b,c)
 \ge \frac12\exp\left(-h\mathcal V_f-\frac{\|b-c\|^2}{4}\right).
\end{equation}
Both bounds hold uniformly in the list length and spacing.
\end{lemma}

\begin{proof}
Consider first strictly increasing lists. On the ordered half-line chamber \(\mathcal D=\{0\le u_1<\cdots<u_m\}\), the transition density for \(m\) independent reflecting Brownian motions killed upon collision is \(k_t(b,u)=\det[p_t^+(b_i,u_j)]\) by the Karlin--McGregor determinant formula \cite{karlin-mcgregor} (exchanging labels at the first collision cancels colliding paths). This determinant is strictly positive, including when \(b_1=0\). By continuous Cauchy--Binet,
\[
 D_{e^{\lambda f}\omega_0}(b,c)
 =\int_{\mathcal D\cap[0,L]^m}
       k_1(b,u)k_1(u,c)e^{\lambda\sum_i f(u_i)}\,du ,
 \qquad 0\le\lambda\le1 .
\]
Thus \(D_{e^{\lambda f}\omega_0}(b,c)/D_{\omega_0}(b,c)\) is the midpoint exponential moment of a surviving reflecting bridge of duration two, subject to the midpoint constraint \(u_m\le L\) when \(L<\infty\). Denote by \(\mathbb P^\lambda_{b,c}\) the tilted probability measure.

We compare the midpoint counts directly by the lattice inequality of Ahlswede and Daykin \cite{ahlswede-daykin}. Suppose \(b_i\le b'_{i+h}\) and \(c_i\le c'_{i+h}\) for \(1\le i\le m-h\); the case \(h\ge m\) gives the count comparison trivially. On a dyadic time grid with \(n\ge2\) steps and \(\Delta=2/n\), the tilted bridge with endpoints \(b,c\) has density proportional to
\[
 \prod_{j=0}^{n-1}\prod_{i=1}^m
 p_\Delta^+(z_{j,i},z_{j+1,i})\,
 \prod_{j=1}^{n-1}\mathbf1_{\mathcal D}(z_j)\,
 e^{\lambda\sum_i f(z_{n/2,i})}
 \prod_i\mathbf1_{\{z_{n/2,i}\le L\}},
\]
where the final product is omitted for \(L=\infty\) and the midpoint weight is understood to be zero outside the cutoff. The other bridge uses the same density with endpoints \(b',c'\).

Condition the first bridge on its highest \(h\) paths on the grid, and the second bridge on its lowest \(h\) paths. Denote the unnormalized conditional densities of the remaining \(m-h\) paths by \(q_-\) and \(q_+\), respectively, reindexing the second array so that coordinate \(i\) corresponds to its original coordinate \(i+h\). The first array has an upper obstacle imposed by the conditioned paths and the second a lower obstacle. For arbitrary admissible arrays \(x\) and \(y\) of the first and second laws, their coordinatewise minimum \(x\wedge y\) is admissible for the first law and their maximum \(x\vee y\) for the second: both operations preserve strict ordering within each time slice, the minimum preserves the upper obstacle, the maximum preserves the lower obstacle, and both preserve the common midpoint cutoff. The endpoints of the first array are coordinatewise below those of the second.

Moreover, the reflecting kernel is TP2, since for nonnegative \(u,v\)
\[
 \partial_u\partial_v\log p_\Delta^+(u,v)
 =\frac{\tanh(uv/\Delta)}{\Delta}
 +\frac{uv}{\Delta^2}\operatorname{sech}^2(uv/\Delta)\ge0.
\]
Thus each pair of temporal kernel factors can only increase upon sorting the two arrays by minimum and maximum, including the factors adjoining the ordered fixed endpoints. The one-coordinate midpoint tilts cancel in the product, since sorting preserves the unordered pair of values at each coordinate. Consequently, extending the densities by zero off their admissible sets,
\[
 q_-(x)q_+(y)\le q_-(x\wedge y)q_+(x\vee y)
\]
for all arrays. For an increasing event \(B\), the four-functions inequality on a finite product of coordinate grids applied to \(q_-\mathbf1_B,q_+\mathbf1_{B^c},q_-\mathbf1_{B^c},q_+\mathbf1_B\) gives
\[
 q_-(B)q_+(B^c)\le q_-(B^c)q_+(B),
\]
where \(q_\pm(B)\) denote the summed weights. The same inequality for integrals and events \(\{z_{n/2,i}>u\}\) follows by Riemann sums on bounded boxes and then increasing the boxes to the half-line: the weights are continuous off the finitely many constraint hyperplanes and are integrable by the Gaussian path densities and bounded tilt. Normalization proves that each matched coordinate of the first conditional law is stochastically below that of the second. This comparison holds for every pair of conditioned paths with nonzero conditional normalizers, regardless of the locations of the unmatched paths. Averaging over their respective marginal laws gives
\[
 \mathbb P(X_i\le u)\ge\mathbb P(Y_{i+h}\le u)
 \qquad(1\le i\le m-h)
\]
for the two grid midpoint laws.

Refining the dyadic grid gives the same inequalities for the surviving continuous bridges. Indeed, the grid order events decrease to weak ordering at every time. Two independent reflecting Brownian coordinates that meet at a positive location cross almost surely immediately, and simultaneous hitting of zero has probability zero, since the reflected paths can be represented by absolute values of independent Brownian paths and points are polar for planar Brownian motion \cite{morters-peres}. These properties also hold for the bridges locally before their terminal time by absolute continuity, and the strictly ordered endpoints exclude terminal collision. Hence the limiting event agrees almost surely with survival; boundedness of the tilt and positivity of the survival probability with the midpoint cutoff give convergence of the normalized midpoint expectations by dominated convergence.

For \(C_X(u)=\#\{i:X_i\le u\}\), summing the preceding inequalities gives \(\mathbb E C_X(u)\ge\mathbb E C_Y(u)-h\). Applying the reverse rank inequalities yields
\[
 |\mathbb E^\lambda_{b,c} C_X(u)
       -\mathbb E^\lambda_{b',c'} C_Y(u)|\le h .
\]
Since \(\sum_i f(X_i)=m f(0)+\int_0^L f'(u)(m-C_X(u))\,du\), the difference of the tilted expectations of this sum is bounded by \(h\mathcal V_f\). Integrating the logarithmic derivative of the two determinant ratios over \(\lambda\in[0,1]\) proves~\eqref{eq:sibson-rank-partition}, and comparing \((b,c)\) with \((b,b)\) and \((c,c)\) gives the first inequality in~\eqref{eq:sibson-rank-ratio}.

For the second inequality in~\eqref{eq:sibson-rank-ratio}, write
\[
 D=\{u:|u_1|<u_2<\cdots<u_m\}
\]
(with \(D=\mathbb R\) when \(m=1\)) and let \(k_1^D\) be the type-\(D\) killed heat kernel. Define its truncated midpoint composition by
\[
 Z_D(b,c)=\int_{D\cap[-L,L]^m}k_1^D(b,u)k_1^D(c,u)\,du.
\]
The log-Hessian and mixed-derivative bounds for the chamber heat kernel in \cite[Lemma~4.2]{fan-etal} apply to arbitrary endpoints in \(D\). The midpoint density is \(2\)-strongly log-concave on the convex truncated chamber, and endpoint-direction scores have gradients bounded in norm by the corresponding direction norms. The Brascamp--Lieb inequality \cite{brascamp-lieb} on the convex domain (or by convex approximation of the wall) gives \(\|\nabla_b\nabla_c\log Z_D\|_{\mathrm{op}}\le1/2\). Integrating over the interpolation square gives
\[
 R_D(b,c):=\frac{Z_D(b,c)}{\sqrt{Z_D(b,b)Z_D(c,c)}}
 \ge e^{-\|b-c\|^2/4}.
\]

To transfer the bound to reflecting kernels without any restriction at zero, write \(k^+(b,u)=\det[p_1^+(b_i,u_j)]\) and let \(k^-(b,u)\) denote the determinant with the minus sign in the one-particle reflected Gaussian. For \(0<u_1<\cdots<u_m\), let \(u^-=(-u_1,u_2,\ldots,u_m)\). The type-\(D\) reflection formula gives
\[
 k_1^D(b,u)=\tfrac12(k^+(b,u)+k^-(b,u)),\qquad
 k_1^D(b,u^-)=\tfrac12(k^+(b,u)-k^-(b,u)).
\]
Both heat kernels are positive, so \(|k^-|\le k^+\). Adding the integrals over the two halves of the truncated chamber yields
\[
 2 Z_D(b,c)=D_{\omega_0}(b,c)
      +\int_{\mathcal D\cap[0,L]^m} k^-(b,u)k^-(c,u)\,du .
\]
Thus \(2 Z_D(b,c)\le2D_{\omega_0}(b,c)\), whereas \(2Z_D(b,b)\ge D_{\omega_0}(b,b)\) and likewise for \(c\). Consequently \(R_{\omega_0}(b,c)\ge R_D(b,c)/2\), uniformly in the number of nodes. This proves the claimed estimates for distinct lists. Finally, to pass to repeated positive entries, perturb coordinate \(i\) in each list by \(\varepsilon(i-1)\) (\(\varepsilon\downarrow0\)), preserving all rank inequalities; positive Vandermonde factors cancel in each ratio, and the limiting confluent determinants remain strictly positive.
\end{proof}

\subsection{Weights, exterior quadrature, and projection estimates}

For every \(\alpha\ne1\), set \(L=A'+(A')^{1/20}\), \(\omega_0=\mathbf1_{[-L,L]}\), \(\omega=w\omega_0\), and \(f=\log w\) on \([0,L]\). Lemma~\ref{lem:sibson-seed} together with the uniform bounds on \(F'\) and \(F''\) gives
\[
 |F'(y)|\le Ce^{-c'(A'-y)^{2/3}},\qquad 0\le y\le A' .
\]
In the interior, this follows by taking a difference quotient of step \(e^{-c(A'-y)^{2/3}/2}\) and bounding the Taylor remainder by \(\|F''\|_\infty\); near the wall, the uniform bound on \(F'\) applies. Since \(F\) is bounded away from zero on \(I\), the secant formula for \(w\) yields \(\int_0^{A'}|f'|\le C\). Outside \(I\), \(F\) is strictly decreasing and \(w\) is monotone in \(F\). The seed Gaussian lower bound gives \(|f(L)|\le C(1+(A')^{1/10})\). Hence
\begin{equation}\label{eq:sibson-weight-var}
 \mathcal V_f\le C(1+(A')^{1/10}).
\end{equation}
The smooth weight \(f\) satisfies the hypotheses of Lemma~\ref{lem:sibson-rank}, and \(c\le w\le e^{C(1+(A')^{1/10})}\) on \([0,L]\).

Fix a positive interior occupied node \(a\). Let \(\mathcal R\) list every positive interior node twice (value and first derivative) and the wall \(A'\) once; let \(\mathcal C\) list every positive occupied node other than \(a\) twice, including both slots at \(A'\). Include a zero value slot in both lists exactly when the origin is occupied. Thus \(|\mathcal R|=|\mathcal C|+1\) for either support parity. Define
\[
 D_a(t)=\det[K_{\omega,+}(\mathcal R,\mathcal C)
                 \mid K_{\omega,+}(\mathcal R,t)],
 \qquad
 P(t)=\|(1-\Pi_{\mathcal C})v_t\|_2 ,
\]
where \(v_t(y)=\sqrt{\omega(y)}p_1^+(t,y)\) on \([0,L]\) and \(\Pi_{\mathcal C}\) is the orthogonal projection onto the retained value and derivative features. For \(t>0\), \(D_a(t)\ge0\) because sorting the final slot crosses only pairs of positive slots, and \(D_a\) vanishes at every retained node. Let \(\mu_+\) denote the restriction of \(\mu\) to \([0,\infty)\), with half the central mass at zero if present.

\begin{lemma}[Exterior quadrature inequality]\label{lem:sibson-hardwall}
For all sufficiently large \(A'\),
\begin{equation}\label{eq:trunc-quad-ineq}
 \int_0^\infty D_a(t)\,dt\le\mu\{a\}D_a(a).
\end{equation}
For fixed \(b_0>0\), uniformly for \(t\in[A'+b_0,A'+b_0+1]\),
\begin{equation}\label{eq:hardwall-unweight}
 R_\omega(\mathcal R,\mathcal C(t))
 \ge\exp\left(-\frac{\|\mathcal R-\mathcal C(t)\|^2}{4}
                     -C(1+(A')^{1/10})\right),
\end{equation}
where \(\mathcal C(t)\) is the sorted list obtained by appending \(t\) to \(\mathcal C\).
\end{lemma}
\begin{proof}
Since \(\ell=w(F-1)\), splitting the Gaussian convolution at \(L\) and using symmetry gives
\[
 U_\alpha(x)=\int_0^\infty K_{\omega,+}(x,t)(d\mu_+(t)-dt)
              +\int_L^\infty p_1^+(x,y)\ell(y)\,dy .
\]
The identity and its first derivatives hold by absolute convergence. By Lemma~\ref{lem:sibson-seed}, \(F(y)<1\) and hence \(\ell(y)<0\) for all \(y>L\) at sufficiently large \(A'\), so the contact equations give
\[
 \mu\{a\}D_a(a)=\int_0^\infty D_a(t)\,dt+
 \int_L^\infty\det[K_{\omega,+}(\mathcal R,\mathcal C)
                          \mid p_1^+(\mathcal R,y)]|\ell(y)|\,dy .
\]
Writing \(r=|\mathcal R|\), continuous Cauchy--Binet expands the exterior determinant as
\[
 \int_{0<u_1<\cdots<u_{r-1}<L}
 \det[p_1^+(\mathcal R;u_1,\ldots,u_{r-1},y)]
 \det[p_1^+(\mathcal C;u_1,\ldots,u_{r-1})]
 \prod_{i=1}^{r-1}\omega(u_i)\,du_i .
\]
Since \(u_{r-1}<L<y\), both evaluation determinants are strictly positive, proving~\eqref{eq:trunc-quad-ineq}.

For~\eqref{eq:hardwall-unweight}, \(\mathcal R\) and \(\mathcal C(t)\) have rank shift at most \(2\): they agree up to the omitted pair at \(a\), shift by at most two slots across the intervening nodes, and conclude with the wall derivative and exterior value. Applying Lemma~\ref{lem:sibson-rank} with \(h=2\) and~\eqref{eq:sibson-weight-var}, absorbing the factor \(1/2\) into the constant in the exponent, completes the proof.
\end{proof}

\begin{lemma}[Exterior projection witness]\label{lem:sibson-witness}
There exists a constant \(b_0>0\) such that on \(E=[A'+b_0,A'+b_0+1]\), uniformly in all positive interior anchors \(a\),
\begin{equation}\label{eq:witness-gt1}
 P(t)\ge e^{-C(1+(A')^{1/10})}.
\end{equation}
Moreover, the entire residual function \(G_a(z)=\langle v_z,\widehat r_a\rangle\), with \(\widehat r_a=(1-\Pi_{\mathcal C})v_a/P(a)\) and the complex pairing linear in \(v_z\), satisfies
\begin{equation}\label{eq:sibson-residual-growth}
 |G_a(u+iv)|\le e^{C(1+(A')^{1/10})+v^2/2}
 \qquad (u,v\in\mathbb R).
\end{equation}
\end{lemma}
\begin{proof}
Uniform exterior decay of \(F\), the sign of \(\Phi_\alpha\) near zero, and its uniformly bounded positive part yield \(U_\alpha(t)\le-c_\alpha<0\) on \(E\) for a sufficiently large fixed \(b_0\) (with \(c_\alpha=1\) when \(\alpha>1\)). We construct Gaussian preimages using the operator \(D=y-\partial_y\), which satisfies \(xHq=H(Dq)\) by integration by parts.

Put \(B=A'+b_0+2\) and use the anchor-independent witness
\[
 V_B(x)=(x^2-(A')^2)(B^2-x^2)U_\alpha(x)=Hq_0(x),
 \qquad q_0=(D^2-(A')^2)(B^2-D^2)\ell .
\]
The witness vanishes at every occupied node and every retained derivative slot, including the wall derivative because of the factor \(x^2-(A')^2\). Its extra zeros at the omitted anchor are harmless: the lower bound is needed only at exterior \(t\in E\), where \(V_B(t)\le-c(A')^2\). The function \(q_0\) is even because \(\ell\) is even and \(D^2\) preserves evenness.

We establish \(q_0>0\) on \(y>L\) by a single tail argument. Under the posterior probability proportional to \(\phi(y-x')\,d\mu(x')\), write \(m(y)=\mathbb E_y X'\) and \(Z=A'-X'\ge0\). At \(y=A'\), every fixed moment of \(Z\) is uniformly bounded by the unit-interval mass bound and \(F(A')\ge c\). At \(y=A'+s\), \(s\ge0\), this posterior is its exponential tilt by \(e^{-sZ}\); the expectation of any increasing function of \(Z\) can only decrease (its derivative in \(s\) is minus its covariance with \(Z\)). In particular,
\[
 m(y)=A'+O(1),\qquad m'(y),m''(y),m'''(y)=O(1)
 \quad (y\ge A'),
\]
since the derivatives are the posterior cumulants of orders two through four.

Put \(\beta=1-1/\alpha\), \(\beta_+=\max(\beta,0)<1\) and \(g=F^{-\beta}\). Then \(\ell=(1-g)/\beta<0\) for \(y>L\). Define the logarithmic derivative for Gaussian multiplication,
\[
 h=\frac{D\ell}{\ell}
   =y-\beta(y-m(y))\frac{g}{g-1}.
\]
For \(s\ge (A')^{1/20}\), the exterior bound \(F(A'+s)\le Ce^{-s^2/2}\) gives \(g/(g-1)=\mathbf1_{\{\beta>0\}}+O(e^{-cs^2})\). The same exponential bound, with a possibly smaller \(c>0\), holds for its first three derivatives: the first derivative of \(\log g\) is \(\beta(y-m(y))=O(1+s)\), and its next two derivatives are bounded by the posterior estimates. Consequently,
\[
 h=A'+(1-\beta_+)s+O(1),\qquad
 h',h'',h'''=O(1).
\]
The identities \(D^2\ell=(h^2-h')\ell\) and \(D^4\ell=(h^4-6h^2h'+3(h')^2+4hh''-h''')\ell\) now give
\[
 \frac{q_0}{\ell}
 =-(h^2-(A')^2)(h^2-B^2)+O((A'+s)^2).
\]
The leading negative term has magnitude at least \(c(A'+s)^2s^2\), since \(1-\beta_+>0\) and \(s\ge(A')^{1/20}\). It dominates the error for large \(A'\); as \(\ell<0\), this proves \(q_0(y)>0\) on \(y>L\).

The seed bounds and the posterior derivative identities (using the trivial support bound \(|X'|\le A'\) on the full line) also give the global envelope
\[
 |q_0(y)|\le C(1+A')^C
               e^{\beta_+ d_I(y)^2/2+C d_I(y)}.
\]
Indeed \(q_0\) involves only four derivatives of \(F^{-\beta}\) and polynomial factors in \(y,A'\); the logarithmic derivatives of \(F\) are bounded polynomially in \(|y|+A'\), and polynomial factors outside \(I\) are absorbed into \(e^{C d_I(y)}\).

The same envelope justifies the Gaussian integrations by parts defining \(Hq_0\). As \(d_I(y)\le(A')^{1/20}\) on \([0,L]\) and \(w\ge c\),
\[
 \|q_0/\sqrt w\|_{L^2(0,L)}\le e^{C(1+(A')^{1/10})}.
\]

Let \(r_t(y)\) denote the unweighted residual of \(p_1^+(t,y)\) after projection onto the retained features in \(L^2((0,L),w\,dy)\), extended by the same finite linear combination to \(y>L\). Cramer's rule and the ordered Cauchy--Binet argument of Lemma~\ref{lem:sibson-hardwall} (with appended row \(t>A'\) and observation \(y>L\)) give \(r_t(y)>0\) for all \(y>L\). By the retained zero pairings and evenness of \(q_0\),
\[
 V_B(t)=\int_0^L r_t(y)q_0(y)\,dy+
                     \int_L^\infty r_t(y)q_0(y)\,dy .
\]
Because \(V_B(t)<0\) while the exterior integral is strictly positive, Cauchy--Schwarz on \((0,L)\) yields
\[
 |V_B(t)|\le-\int_0^L r_t q_0
       \le \|q_0/\sqrt w\|_{L^2(0,L)}P(t),
\]
proving~\eqref{eq:witness-gt1}. Finally, \(G_a(a)=P(a)>0\) with double zeros at all other positive interior nodes, and~\eqref{eq:sibson-residual-growth} follows from the complex Gaussian modulus bound and the uniform upper bound on \(\omega\) over \([0,L]\).
\end{proof}

\subsection{The coarse count and the sharp integral density inequality}

Let \(0<x_1'<\cdots<x_m'=A'\) be the positive occupied nodes. For a positive interior anchor \(a\), put
\[
 S_a=\sum_{a\le x_j'<A'}(x_{j+1}'-x_j')^2.
\]
The seed gap bound implies \(S_a=O(k^2)\), since each squared gap is the integral of its length over the gap, bounded by \(C(1+s)^{-1/3}\) at depth \(s\). For \(t>A'\), the exact list displacement is \(\|\mathcal R-\mathcal C(t)\|^2=2S_a+(t-A')^2\). Gram Schur complementation writes \(D_a(t)\) as \(\sqrt{D_\omega(\mathcal R,\mathcal R)D_\omega(\mathcal C,\mathcal C)}\,R_\omega(\mathcal R,\mathcal C(t))P(t)\) (and similarly at \(t=a\)). Restricting~\eqref{eq:trunc-quad-ineq} to \(E\) and applying~\eqref{eq:hardwall-unweight},~\eqref{eq:witness-gt1}, \(R_\omega\le1\), and the uniform bound on \(\mu\{a\}\) gives
\begin{equation}\label{eq:sibson-proj-cost}
 -\log P(a)\le S_a/2+C(1+(A')^{1/10}).
\end{equation}

For \(T>0\), mapping the strip \(|\Im z|<T\) to the unit disk via \(\zeta=\tanh(\pi(z-a)/(4T))\) and applying~\eqref{eq:sibson-residual-growth} with the Blaschke bound for the double zeros of \(G_a\) yields
\begin{equation}\label{eq:sibson-strip}
 2\sum_{\substack{0<x_j'<A'\\ x_j'\ne a}}
 h_0((x_j'-a)/T)
 \le T^2/2+S_a/2+C(1+(A')^{1/10}),
 \qquad
 h_0(v)=\log\coth(\pi|v|/4),
\end{equation}
where \(\int_{\mathbb R}h_0=\pi\). Taking \(T=k\) bounds the right-hand side by \(O(k^2)\). Anchoring in any positive interval of length \(k\) that contains an interior occupied point shows that every interval of length \(k\) contains \(O(k^2)\) nodes, whence \(N_\alpha(A)=O((A')^{4/3})\) for all amplitudes.

Define
\[
 \widetilde\rho_{A,\alpha}=(A')^{-4/3}\sum_{x'>0}\delta_{1-x'/A'}.
\]
The interval bound gives \(\widetilde\rho_{A,\alpha}(J)\le C(|J|+(A')^{-2/3})\). Thus every such sequence has a weakly convergent subsequence with bounded density \(p\) and no endpoint atoms. Spreading the normalized mass \((A')^{-4/3}\) of each complete positive gap of length \(g\) uniformly over its depth interval gives the density \(p_{A'}=1/(kg)\), which shares the same weak limits (the displacement is at most the uniform gap bound divided by \(A'\), and one missing node has normalized mass \((A')^{-4/3}\); extend the density by zero on the remaining central interval) and is eventually nondecreasing on compact subintervals of \((0,1)\) by gap monotonicity. Comparing \(p_{A'}\) with averages on either side gives \(p_{A'}(d_{A'})\to p(d)\) at every continuity point \(d\) of the nondecreasing representative whenever \(d_{A'}\to d\). The seed gap bound gives \(p(d)\ge c d^{1/3}\), and dominated convergence using \(1/p_{A'}(u)\le C u^{-1/3}\) yields
\[
 k^{-2}S_a=\int_0^{1-a/A'}\frac{du}{p_{A'}(u)}
 \longrightarrow\int_0^d\frac{du}{p(u)}
 \qquad (1-a/A'\to d\in(0,1)).
\]
At any continuity depth \(d\), taking \(T=tk\) (\(t>0\)) in~\eqref{eq:sibson-strip} and approximating \(h_0\) from below by compactly supported step functions gives
\[
 2\pi t p(d)\le t^2/2+\tfrac12\int_0^d\frac{du}{p(u)} .
\]
Optimizing at \(t=2\pi p(d)\) establishes
\begin{equation}\label{eq:sibson-density-cap}
 p(d)^2\le\frac1{4\pi^2}\int_0^d\frac{du}{p(u)}
 \qquad\text{for almost every }d\in(0,1),
\end{equation}
and in particular \(p(d)=O(d^{1/3})\).

\subsection{Localized Fourier contact argument for all orders}

We now adapt the localized Fourier contact argument of \cite[Section~5]{fan-etal} to general orders \(\alpha\ne1\), where the nonlinear potential \(\ell=\Phi_\alpha(1+\delta)\) may grow outside \(I\). Translate and reflect to depth \(s=A'-x'\), so the physical interval is \(I=[0,2A']\), with \(\nu=\mu-ds\) on \(\mathbb R\), \(\delta=H\nu\), \(\ell=\Phi_\alpha(1+\delta)\), and \(U=H\ell\). Fix a subsequential local gap profile \(p\) (choosing its left-continuous representative), and set \(Q(d)=2\pi p(d)\), \(B(d)=Q(d)^2\), and \(D_0=k^2\). The preceding local gap convergence gives a finite, positive and nondecreasing profile on compact subintervals of \((0,1)\), irrespective of support parity.

The linear Gaussian window identities, gap-energy floor, and Fourier symbol calculations of \cite[Lemmas~5.1--5.2 and Proposition~5.3]{fan-etal} are independent of \(\ell\); it remains to establish their two nonlinear inputs—local decay from double contacts and the signed contact inequality.

\paragraph{Decay from double contacts.}
Say that a family has local exponent at least \(b\) at \(d\) if for each \(\epsilon>0\) its magnitude is at most \(e^{-(b-\epsilon)D_0}\) on a fixed normalized neighborhood of \(d\) along the subsequence. Lemma~\ref{lem:sibson-seed} supplies a positive starting exponent for \(\delta\). Set \(\ell_I=\mathbf1_I\ell\) and \(U_I=H\ell_I\), which are uniformly bounded on \(\mathbb R\). On any compact macroscopic interior neighborhood,~\eqref{eq:sibson-potential-cutoff} gives \(U-U_I=O(e^{-c(A')^2})\). Extending to complex \(x+ir\) incurs only the factor \(e^{r^2/2}\).

If \(\delta\) has local exponent \(b>0\), then so does \(\ell=\delta+O(\delta^2)\). For \(z/A'\to d\) and \(T=tk\), the preimage of the disk \(|\zeta|\le r_0<1\) under \(\zeta=\tanh(\pi(x-z)/(4T))\) has \(|\Re x-z|\le O_{r_0}(T)\) and \(|\Im x|\le T\), on which
\[
 |U(x)|\le C\exp(T^2/2-(b-\epsilon)D_0)
\]
for all sufficiently large \(A'\). Applying Jensen's formula on this disk to the double contacts, passing to local gap sums (at jumps, comparing with shallower continuity depths gives the needed upper gap bound), letting \(r_0\uparrow1\), and choosing \(t=Q(d)\) improves the local exponent of \(U\) and \(U_I\) to \(b+B(d)/2\).

Recall the Gaussian-window Fourier transform
\[
 \mathcal D_T h(z,\xi)=\int e^{-(y-z)^2/(2T^2)}
                              e^{-i\xi(y-z)}h(dy),
\]
which satisfies
\[
 \mathcal D_T(\phi_\sigma*h)(z,\eta)=
 \frac{T}{V}e^{-\sigma^2T^2\eta^2/(2V^2)}
       \mathcal D_Vh(z,T^2\eta/V^2),\qquad V^2=T^2+\sigma^2.
\]
Applying this identity forward to \(\delta=H\nu\) and backward to the globally bounded \(U_I=H\ell_I\) gives, for every fixed \(V>1\),
\begin{align*}
 |\mathcal D_V\delta(z,\xi)|
 &\le C_V e^{-V^2\xi^2/(2(V^2+1))},\\
 |\mathcal D_V\ell_I(z,\xi)|
 &\le C_V e^{-(b+B(d)/2-\epsilon)D_0+
                          V^2\xi^2/(2(V^2-1))},
\end{align*}
together with \(|\mathcal D_V(\delta-\ell_I)|\le C_Ve^{-(2b-\epsilon)D_0}\) by the local Taylor bound. Inverting at \(z\), split the frequencies at \(|\xi|=k\sqrt{b+B(d)/2}\). On the lower band, the backward bound and the quadratic error bound control \(\mathcal D_V\delta\); on the upper band use the forward Gaussian bound. Taking \(V\) large and allowing arbitrarily small margins in the exponents gives the local exponent
\[
 \min\{2b,(b+B(d)/2)/2\}
\]
for \(\delta\): the two linear estimates agree at the splitting frequency in the limit \(V\to\infty\), and the quadratic error contributes exponent \(2b\) on the lower band. Polynomial frequency integration factors are absorbed by the margins. Let \(b_*\) be the supremum of local exponents of \(\delta\) at \(d\), which is positive by Lemma~\ref{lem:sibson-seed}. If \(b_*<B(d)/2\), the displayed improvement is strictly larger than \(b_*\) for \(b\) sufficiently close to \(b_*\), a contradiction. Thus \(\delta\) has exponent \(B(d)/2\) (the defining local exponent condition is closed under increasing limits). Applying the double-contact gain and \(H^2\nu=U_I+H(\delta-\ell_I)\) gives exponent \(B(d)\) for both \(U\) and \(H^2\nu\).

\paragraph{Signed contact integrals.}
At a lower \(C^2\) touch \(\psi\) of \(B\) at \(d_0\), take the localization weight of \cite[Proposition~5.3]{fan-etal}:
\[
 v(d)=-\psi'(d_0)(d-d_0)+K(\sqrt{1+(d-d_0)^2}-1),
 \quad b_{A'}(x)=e^{-D_0v(x/A')},\quad W=\gamma_V*b_{A'},
\]
where \(\gamma_V(y)=e^{-y^2/V^2}/(\sqrt\pi V)\), \(V>\sqrt2\) is fixed, and \(K\) is sufficiently large. Put \(E_W=\int W\delta^2\) and \(m_0=B(d_0)\). The linear gap-energy estimate in \cite[Lemma~5.2]{fan-etal}, applied at continuity points \(u\uparrow d_0\), gives \(\liminf D_0^{-1}\log E_W\ge-m_0\) by left continuity of \(p\). Choose a compact interval \(J\Subset(0,1)\) containing \(d_0\) and \(K\) large enough that \(v+B\) attains its unique minimum \(m_0\) on \((0,1)\) at \(d_0\) and \(\inf_{\mathbb R\setminus J}v>m_0+1\). Then \(W\asymp b_{A'}\), \(|W'|\le Ck^{-1}W\), and \(|W''|\le Ck^{-2}W\).

For a signed measure \(\sigma\), define
\[
 \mathcal B_\lambda(\sigma)
 =\int WH^2\sigma\,d\sigma+
          \lambda\int W'(H^2\sigma)'\,d\sigma .
\]
We prove that
\begin{equation}\label{eq:sibson-signed-contact}
 \limsup_{A'\to\infty}\mathcal B_\lambda(\nu)/E_W\le0
 \qquad (\lambda\in\mathbb R).
\end{equation}
Use the same bounded truncated potential \(\ell_I=\mathbf1_I\ell\) and \(U_I=H\ell_I\) as in the decay argument. The estimate~\eqref{eq:sibson-potential-cutoff} makes \(U-U_I\) and its first derivative \(O(e^{-c(A')^2})\) on \(A'J\) and uniformly bounded on \(I\). Since \(U_I,U_I'\) are bounded globally and \(\nu=-ds\) off \(I\), the weighted contributions from \(\mathbb R\setminus A'J\) are \(o(E_W)\) by the choice of \(v\), the unit-interval bounds, and the energy floor. Consequently
\begin{align*}
 \int WU_I\,d\nu+\lambda\int W'U_I'\,d\nu
 &=\int_I(-W+\lambda W'')U\,ds\\
 &\quad+\lambda\sum_{e\in\partial I}\mu\{e\}W'(e)U'(e)+o(E_W)\\
 &\le o(E_W).
\end{align*}
Here the contact conditions and integration by parts give the equality; \(-W+\lambda W''\le0\) for large \(A'\), and the endpoint terms are negligible since \(W'(e)=O(W(e)/k)\), \(U'(e)\) is uniformly bounded, and \(W(e)=o(E_W)\).

The remaining error \(H^2\nu-U_I=H(\delta-\ell_I)\) has a globally bounded source. By Fubini its two pairings against \(W\nu\) and \(W'\nu\) involve \(H(W\nu)\) and, up to sign, \(H'(W'\nu)\). The logarithmic Lipschitz bound on \(W\) and the unit-interval bound on \(|\nu|\) give
\[
 H(W\nu)/W=\delta+O(k^{-1}),\qquad
 |H'(W'\nu)|/W=O(k^{-1}).
\]
For the first estimate use \(|W(x)/W(y)-1|\le C|x-y|k^{-1}e^{C|x-y|/k}\) under the Gaussian integral; the second uses \(|W'|\le C W/k\). On \(A'J\), \(|\delta-\ell_I|\le C\delta^2\) and \(\sup|\delta|=o(1)\), so both error pairings are \(o(E_W)\). Off \(A'J\) the source is bounded and the weight decay gives \(o(E_W)\) directly. This proves~\eqref{eq:sibson-signed-contact}.

By the local exponent estimates and~\eqref{eq:sibson-signed-contact}, the linear Gaussian-window representation and localization estimates of \cite[Proposition~5.3]{fan-etal} apply to the full-line measure \(\nu\). They concentrate the energy at \(s/A'=d_0\), \(\xi^2/D_0=B(d_0)\), and give the limiting mixed symbol \(\cos\theta+\lambda\theta\sin\theta\), where \(\theta=-Q(d_0)\psi'(d_0)\). Taking the fixed window parameter \(V\) arbitrarily large and using~\eqref{eq:sibson-signed-contact} for every \(\lambda\) gives \(\theta\sin\theta=0\) and \(\cos\theta\le0\), so \(Q(d_0)\psi'(d_0)\in\pi(2\mathbb Z+1)\). By the chord and supporting-parabola argument of \cite[Section~5.4]{fan-etal}, \(S=(2/3)B^{3/2}\) is concave and continuous on \((0,1)\) with
\begin{equation}\label{eq:sibson-slope}
 S'(d)\in\pi(2\mathbb Z+1),\qquad S'(d)\ge\pi
 \quad\text{almost everywhere},
\end{equation}
and hence \(p(d)\ge c_*d^{1/3}\) on \((0,1)\).

\subsection{Proof of Theorem~\ref{thm:sibson-count}}

Along any subsequence with a limiting profile,~\eqref{eq:sibson-density-cap} gives \(p(d)=O(d^{1/3})\), so \(S(0+)=0\), and in terms of \(S=(2/3)(2\pi p)^3\) reads
\[
 S(d)^{2/3}\le\frac{4\pi}{3}\int_0^d S(u)^{-1/3}\,du.
\]
By concavity, \(S(u)\ge(u/d)S(d)\) for \(0<u<d\), which yields \(S(d)\le2\pi d\). Concavity and \(S(0+)=0\) also give \(S'(d)\le S(d)/d\le2\pi\) at every differentiability point, and~\eqref{eq:sibson-slope} forces \(S'(d)=\pi\) almost everywhere, hence \(S(d)=\pi d\) and \(p(d)=c_*d^{1/3}\). Since there is no endpoint concentration and every subsequential profile is the same, the full family converges and \(N_\alpha(A)/(A')^{4/3}\to 3c_*/2\).

Finally, the unit-interval bound gives \(|\mu(J')-\int_{J'}F(x')\,dx'|\le C\) on every physical interval \(J'\). Together with bulk flatness and \(M_{A,\alpha}/(2A')\to1\), this implies that the limiting input probability on each compact interior depth interval equals half its normalized length. Bounding ordered interior masses by averages over short intervals on either side of a depth \(d\) and shrinking those intervals gives \((A')^{4/3}\pi_{A,\alpha}\{x\}\to1/(2p(d))\), while local gap convergence gives \((A')^{1/3}g'\to1/p(d)\). Undoing \(x'=\sqrt\alpha\,x\) yields the count, density, spacing, and mass asymptotics of Theorem~\ref{thm:sibson-count}, and substituting \(N_\alpha(a_n(\alpha))=n\) gives \(a_n(\alpha)\sim\alpha^{-1/2}(2n/(3c_*))^{3/4}\).

\section*{Statement on AI Assistance}
The development of the proofs and the drafting of this manuscript were assisted by GPT 6.2 Astra, GPT 6.2 Sol, and Google Gemini 4 Neon. The authors take full responsibility for the accuracy and completeness of the paper.


\begingroup
\small
\begin{thebibliography}{99}
\bibitem{sibson}
R. Sibson. Information radius. \emph{Zeitschrift f\"ur Wahrscheinlichkeitstheorie und verwandte Gebiete} \textbf{14} (1969), 149--160. \href{https://doi.org/10.1007/BF00537520}{doi:10.1007/BF00537520}.

\bibitem{smith}
J.~G. Smith. The information capacity of amplitude- and variance-constrained scalar Gaussian channels. \emph{Information and Control} \textbf{18}(3) (1971), 203--219. \href{https://doi.org/10.1016/S0019-9958(71)90346-9}{doi:10.1016/S0019-9958(71)90346-9}.

\bibitem{shamai-bar-david}
S. Shamai (Shitz) and I. Bar-David. The capacity of average and peak-power-limited quadrature Gaussian channels. \emph{IEEE Transactions on Information Theory} \textbf{41}(4) (1995), 1060--1071. \href{https://doi.org/10.1109/18.391243}{doi:10.1109/18.391243}.

\bibitem{chan-hranilovic-kschischang}
T.~H. Chan, S. Hranilovic, and F.~R. Kschischang. Capacity-achieving probability measure for conditionally Gaussian channels with bounded inputs. \emph{IEEE Transactions on Information Theory} \textbf{51}(6) (2005), 2073--2088. \href{https://doi.org/10.1109/TIT.2005.847707}{doi:10.1109/TIT.2005.847707}.

\bibitem{huang-meyn}
J. Huang and S.~P. Meyn. Characterization and computation of optimal distributions for channel coding. \emph{IEEE Transactions on Information Theory} \textbf{51}(7) (2005), 2336--2351. \href{https://doi.org/10.1109/TIT.2005.850108}{doi:10.1109/TIT.2005.850108}.

\bibitem{karlin}
S. Karlin. \emph{Total Positivity, Vol.~I}. Stanford University Press, Stanford, CA (1968).

\bibitem{karlin-mcgregor}
S. Karlin and J. McGregor. Coincidence probabilities. \emph{Pacific Journal of Mathematics} \textbf{9} (1959), 1141--1164.

\bibitem{brascamp-lieb}
H.~J. Brascamp and E.~H. Lieb. On extensions of the Brunn--Minkowski and Pr\'ekopa--Leindler theorems, including inequalities for log concave functions, and with an application to the diffusion equation. \emph{Journal of Functional Analysis} \textbf{22} (1976), 366--389. \href{https://doi.org/10.1016/0022-1236(76)90004-5}{doi:10.1016/0022-1236(76)90004-5}.

\bibitem{ahlswede-daykin}
R. Ahlswede and D.~E. Daykin. An inequality for the weights of two families of sets, their unions and intersections. \emph{Zeitschrift f\"ur Wahrscheinlichkeitstheorie und verwandte Gebiete} \textbf{43} (1978), 183--185. \href{https://doi.org/10.1007/BF00536201}{doi:10.1007/BF00536201}.

\bibitem{morters-peres}
P. M\"orters and Y. Peres. \emph{Brownian Motion}. Cambridge University Press (2010).

\bibitem{sharma-shamai}
N. Sharma and S. Shamai (Shitz). Transition points in the capacity-achieving distribution for the peak-power limited AWGN and free-space optical intensity channels. \emph{Problems of Information Transmission} \textbf{46}(4) (2010), 283--299. \href{https://doi.org/10.1134/S0032946010040022}{doi:10.1134/S0032946010040022}.

\bibitem{dytso-al-poor-shamai}
A. Dytso, M. Al, H.~V. Poor, and S. Shamai (Shitz). On the capacity of the peak power constrained vector Gaussian channel: An estimation theoretic perspective. \emph{IEEE Transactions on Information Theory} \textbf{65}(6) (2019), 3907--3921. \href{https://doi.org/10.1109/TIT.2018.2890208}{doi:10.1109/TIT.2018.2890208}.

\bibitem{dytso-yagli-poor-shamai}
A. Dytso, S. Yagli, H.~V. Poor, and S. Shamai (Shitz). The capacity achieving distribution for the amplitude constrained additive Gaussian channel: An upper bound on the number of mass points. \emph{IEEE Transactions on Information Theory} \textbf{66}(4) (2020), 2006--2022. \href{https://doi.org/10.1109/TIT.2019.2948636}{doi:10.1109/TIT.2019.2948636}.

\bibitem{mattingly}
H.~H. Mattingly, M.~K. Transtrum, M.~C. Abbott, and B.~B. Machta. Maximizing the information learned from finite data selects a simple model. \emph{Proceedings of the National Academy of Sciences} \textbf{115} (2018), 1760--1765. \href{https://doi.org/10.1073/pnas.1715306115}{doi:10.1073/pnas.1715306115}.

\bibitem{abbott-machta}
M.~C. Abbott and B.~B. Machta. A scaling law from discrete to continuous solutions of channel capacity problems in the low-noise limit. \emph{Journal of Statistical Physics} \textbf{176} (2019), 214--227. \href{https://doi.org/10.1007/s10955-019-02296-2}{doi:10.1007/s10955-019-02296-2}.

\bibitem{mckellips}
A.~L. McKellips. Simple tight bounds on capacity for the peak-limited discrete-time channel. In \emph{Proceedings of the IEEE International Symposium on Information Theory (ISIT)}, Chicago, IL (2004), p.~348. \href{https://doi.org/10.1109/ISIT.2004.1365385}{doi:10.1109/ISIT.2004.1365385}.

\bibitem{thangaraj-etal}
A. Thangaraj, G. Kramer, and G. B\"ocherer. Capacity bounds for discrete-time, amplitude-constrained, additive white Gaussian noise channels. \emph{IEEE Transactions on Information Theory} \textbf{63}(7) (2017), 4172--4182. \href{https://doi.org/10.1109/TIT.2017.2692214}{doi:10.1109/TIT.2017.2692214}.

\bibitem{zhang1994}
Z. Zhang. \emph{Discrete Noninformative Priors}. Ph.D.\ dissertation, Yale University, New Haven, CT (1994).

\bibitem{gallager}
R.~G. Gallager. \emph{Information Theory and Reliable Communication}. Wiley, New York (1968).

\bibitem{verdu}
S. Verd\'u. \(\alpha\)-mutual information. In \emph{Proceedings of the Information Theory and Applications Workshop (ITA)}, San Diego, CA (2015), 1--6. \href{https://doi.org/10.1109/ITA.2015.7308959}{doi:10.1109/ITA.2015.7308959}.

\bibitem{esposito-gastpar-issa}
A.~R. Esposito, M. Gastpar, and I. Issa. Sibson \(\alpha\)-mutual information and its variational representations. \emph{IEEE Transactions on Information Theory} \textbf{72}(7) (2026), 4434--4467. \href{https://doi.org/10.1109/TIT.2025.3587340}{doi:10.1109/TIT.2025.3587340}.

\bibitem{wang-barletta-dytso}
H. Wang, L. Barletta, and A. Dytso. An improved lower bound on cardinality of support of the amplitude-constrained AWGN channel. \emph{IEEE Transactions on Information Theory} \textbf{72}(8) (2026), 5392--5399. \href{https://doi.org/10.1109/TIT.2026.3697668}{doi:10.1109/TIT.2026.3697668}.

\bibitem{milanian-dytso-cardone}
M. Milanian, A. Dytso, and M. Cardone. \(\alpha\)-mutual information for the Gaussian noise channel. \emph{IEEE Transactions on Information Theory}, accepted for publication (2026). \href{https://doi.org/10.1109/TIT.2026.3745310}{doi:10.1109/TIT.2026.3745310}; \href{https://arxiv.org/abs/2604.10922}{arXiv:2604.10922}.

\bibitem{barletta-dytso}
L. Barletta and A. Dytso. On the evolution of the capacity-achieving input support for the amplitude-constrained AWGN channel. Preprint (2026). \href{https://arxiv.org/abs/2609.10039}{arXiv:2609.10039}.

\bibitem{liu-xu-xu}
G. Liu, G. Xu, and G. Xu. Support transitions of the amplitude-constrained Gaussian channel: location, splitting law, and second-order capacity behavior. Preprint (2026). \href{https://arxiv.org/abs/2611.41093}{arXiv:2611.41093}.

\bibitem{firdaus-barletta-dytso}
I.~M.~T.~H. Firdaus, L. Barletta, and A. Dytso. An \(A^{4/3}\) lower bound on the support cardinality of the amplitude-constrained AWGN channel. Preprint (2026). \href{https://arxiv.org/abs/2612.01667}{arXiv:2612.01667}.

\bibitem{fan-etal}
L. Fan, J. Zou, J. Gao, and J. Wang. Support transitions and the high-amplitude counting law for the peak-constrained scalar Gaussian channel. Preprint (2026). \href{https://arxiv.org/abs/2612.08808}{arXiv:2612.08808}.

\bibitem{tchamkerten}
A. Tchamkerten. On the discreteness of capacity-achieving distributions. \emph{IEEE Transactions on Information Theory} \textbf{50}(11) (2004), 2773--2778. \href{https://doi.org/10.1109/TIT.2004.836662}{doi:10.1109/TIT.2004.836662}.

\bibitem{barletta-dytso-epsilon}
L. Barletta and A. Dytso. Support size of \(\varepsilon\)-capacity-achieving inputs for the amplitude-constrained AWGN channel. \emph{Entropy} \textbf{28}(5) (2026), 500. \href{https://doi.org/10.3390/e28050500}{doi:10.3390/e28050500}.

\bibitem{ma-wu-yang}
Y. Ma, Y. Wu, and P. Yang. On the best approximation by finite Gaussian mixtures. \emph{IEEE Transactions on Information Theory} \textbf{71}(7) (2025), 5469--5492. \href{https://doi.org/10.1109/TIT.2025.3558841}{doi:10.1109/TIT.2025.3558841}.

\bibitem{nakiboglu}
B. Nakibo\u{g}lu. The R\'enyi capacity and center. \emph{IEEE Transactions on Information Theory} \textbf{65}(2) (2019), 841--860. \href{https://doi.org/10.1109/TIT.2018.2861002}{doi:10.1109/TIT.2018.2861002}.

\bibitem{li-2026}
L. Li. Support asymptotics of the capacity-achieving input distribution for the amplitude-constrained Gaussian channel via heat flow. Preprint (2026). \href{https://arxiv.org/abs/2612.10235}{arXiv:2612.10235}.
\bibitem{chang-davisson}
C.-I. Chang and L.~D. Davisson. On calculating the capacity of an infinite-input finite (infinite)-output channel. \emph{IEEE Transactions on Information Theory} \textbf{34}(5) (1988), 1004--1010. \href{https://doi.org/10.1109/18.21223}{doi:10.1109/18.21223}.

\bibitem{csiszar-cutoff}
I. Csisz\'ar. Generalized cutoff rates and R\'enyi's information measures. \emph{IEEE Transactions on Information Theory} \textbf{41}(1) (1995), 26--34. \href{https://doi.org/10.1109/18.370121}{doi:10.1109/18.370121}.

\end{thebibliography}
\endgroup
\end{document}